\documentclass[11pt]{article}

\usepackage[margin=1in]{geometry}
\usepackage[utf8]{inputenc}
\usepackage[T1]{fontenc}
\usepackage{lmodern}
\usepackage{microtype}
\usepackage{amsmath,amssymb,amsthm,mathtools}
\usepackage{algorithm}
\usepackage{algpseudocode}
\usepackage{graphicx}
\usepackage{booktabs}
\usepackage{enumitem}
\usepackage{xcolor}
\usepackage{placeins}

\usepackage[numbers,sort&compress]{natbib}
\usepackage[colorlinks=true,linkcolor=blue,citecolor=blue,urlcolor=blue]{hyperref}
\usepackage{aliascnt}
\theoremstyle{plain}
\newtheorem{theorem}{Theorem}[section]
\newaliascnt{proposition}{theorem}
\newtheorem{proposition}[proposition]{Proposition}
\aliascntresetthe{proposition}

\newaliascnt{lemma}{theorem}
\newtheorem{lemma}[lemma]{Lemma}
\aliascntresetthe{lemma}

\newaliascnt{corollary}{theorem}
\newtheorem{corollary}[corollary]{Corollary}
\aliascntresetthe{corollary}

\theoremstyle{definition}

\newaliascnt{assumption}{theorem}

\aliascntresetthe{assumption}

\newaliascnt{remark}{theorem}
\newtheorem{remark}[remark]{Remark}
\aliascntresetthe{remark}

\usepackage[capitalise,noabbrev,nameinlink]{cleveref}
\crefname{proposition}{proposition}{propositions}
\Crefname{proposition}{Proposition}{Propositions}
\crefname{lemma}{lemma}{lemmas}
\Crefname{lemma}{Lemma}{Lemmas}
\crefname{corollary}{corollary}{corollaries}
\Crefname{corollary}{Corollary}{Corollaries}
\crefname{remark}{remark}{remarks}
\Crefname{remark}{Remark}{Remarks}
\crefname{assumption}{assumption}{assumptions}
\Crefname{assumption}{Assumption}{Assumptions}
\crefname{section}{Section}{Sections}
\crefname{subsection}{Subsection}{Subsections}
\crefname{appendix}{Appendix}{Appendices}
\Crefname{appendix}{Appendix}{Appendices}

\newcommand{\us}{\underline{s}}
\newcommand{\os}{\overline{s}}
\newcommand{\cG}{\mathcal{G}}
\newcommand{\cC}{\mathcal{C}}
\newcommand{\cD}{\mathcal{D}}
\newcommand{\cW}{\mathcal{W}}
\newcommand{\cA}{\mathcal{A}}
\newcommand{\cB}{\mathcal{B}}

\newcommand{\cT}{\mathcal{T}}
\newcommand{\Vh}{V_h}
\newcommand{\Vks}{{\mathbb{V}_{\kappa,s}}}
\newcommand{\HS}{\mathcal{L}_2}
\newcommand{\LL}{\mathcal{L}}

\newcommand{\R}{\mathbb{R}}
\newcommand{\E}{\mathbb{E}}
\newcommand{\Dom}{\operatorname{Dom}}

\newcommand{\dist}{\operatorname{dist}}
\newcommand{\diam}{\operatorname{diam}}

\AtBeginDocument{%
  \providecommand{\doi}[1]{doi:\,\href{https://doi.org/#1}{\nolinkurl{#1}}}%
}

\begin{document}
\urldef{\codeurl}\url{https://github.com/ruzayqat/Whittle_Matern_sampling}

\title{Simulation and Inference of Gaussian Whittle--Mat\'ern Fields with Spatially Varying Smoothness}
\author{%
  Hamza Ruzayqat\thanks{Applied Mathematics Department, University of Colorado Boulder, Boulder, CO 80309, USA. Email: \texttt{hamza.ruzayqat@colorado.edu}}
  \and Wenyu Lei\thanks{School of Mathematical Sciences, University of Electronic Science and Technology of China, Chengdu 611731, China. Email: \texttt{wenyu.lei@uestc.edu.cn}}
  \and David Bolin\thanks{Computer, Electrical and Mathematical Sciences and Engineering Division (CEMSE), King Abdullah University of Science and Technology (KAUST), Thuwal 23955, Saudi Arabia. Emails: \texttt{david.bolin@kaust.edu.sa}, \texttt{george.turkiyyah@kaust.edu.sa}, \texttt{omar.knio@kaust.edu.sa}}
  \and George Turkiyyah\footnotemark[3]
  \and Omar Knio\footnotemark[3]
}
\date{}

\maketitle

\begin{abstract}
We consider Whittle--Mat\'ern Gaussian fields with spatially varying smoothness. The fields solve a fractional-order stochastic partial differential equation driven by white noise and governed by a variable-order integral operator with a heterogeneous Bessel-type kernel. We prove that, on suitably graded meshes, the finite element covariance kernel converges at the rate $h^{\min(4\us-d/2,\,p+1)-\varepsilon}$, where $\us$ is the minimum fractional order and $p$ is the finite element polynomial degree. To address the computational challenges posed by the dense matrices arising in this formulation, we exploit low-rank structure through tile low-rank and hierarchical low-rank representations of the discretized operator. We also develop a scalable method for evaluating the likelihood when these fields are used as latent spatial processes in Bayesian models for heterogeneous spatial data. Numerical experiments verify the predicted convergence rates and assess the method on irregular geometries and in the presence of sharp changes in smoothness across interfaces. To illustrate the method in practice, we apply the model to ERA5 skin temperature data over a continental-scale domain with $\sim \,26,000$ observations and eight regions, estimating region-dependent smoothness, inverse range, scale, and noise parameters.
\end{abstract}


\section{Introduction}\label{sec:intro}

Gaussian random fields are a fundamental modeling tool in spatial statistics, geostatistics, and uncertainty quantification. They are most often specified through their covariance function, and the Mat\'ern family \citep{Matern1960} is the most widely used, with a smoothness parameter $\nu>0$ that controls the mean-square differentiability of the field. A key observation due to \citet{Whittle1963} is that the Mat\'ern field with smoothness $\nu = 2s-d/2$ on $\R^d$ is the stationary solution of the fractional SPDE $(\kappa^2-\Delta)^s u = \mu^{-1}\cW$, where $\cW$ is Gaussian white noise, $\kappa>0$ is an inverse range parameter, the practical correlation range being $\rho=\sqrt{8\nu}/\kappa$ \citep{LindgrenRueLindstrom2011}, and $\mu>0$ is a scaling parameter. Building on this link, \citet{LindgrenRueLindstrom2011} proposed approximating the SPDE with a finite element (FE) method on a bounded domain, $\cD$, obtaining a sparse Gaussian Markov random field that enables scalable Bayesian inference for large spatial datasets. Their construction has since become a standard tool \citep{LindgrenBolinRue2022} and has been extended to non-stationary covariances with spatially varying range, anisotropy, and domain geometry \citep{Fuglstad2015,Bakka2019}.

A persistent limitation shared by these constructions is that the smoothness $\nu$ is a fixed global constant. In many applications this is unrealistic. For instance, temperature fields are smoother over the ocean than over land, and subsurface permeability changes regularity abruptly between geological layers. Accommodating such phenomena requires a model in which the Mat\'ern smoothness $\nu(x)$ varies continuously over the domain, or equivalently, the fractional order $s(x) = (\nu(x)+d/2)/2$ of the SPDE operator depends on position. While non-stationary extensions that let the range or variance vary spatially are well established (including explicit covariance constructions via space deformations \citep{SampsonGuttorp1992}, process convolutions \citep{Higdon2002}, and locally-varying bandwidth kernels \citep{PaciorekSchervish2006}, as well as SPDE-based deformation approaches \citep{Hildeman2021}), spatially varying smoothness introduces genuinely new mathematical difficulties. This is because the kernel singularity changes character from point to point and the solution regularity near $\partial\cD$ is governed by the local value of $s$, and therefore, classical FE convergence theory for fixed-order operators no longer applies.

In our previous work \citep{RuzayqatLeiBolin2026}, we addressed these difficulties by formulating the variable-order operator as an integral operator with a position-dependent Bessel-type kernel, rather than through a spectral power of a second-order operator. That work established the variational framework, proved well-posedness and regularity, and introduced an FE sampling algorithm illustrated by one-dimensional numerical experiments.
Extending this approach to multiple spatial dimensions is however computationally challenging, because the FE stiffness matrix for the variable-order integral operator is dense, making computations with the full matrix prohibitively expensive at scale. In the present work, we address this challenge by exploiting low-rank structure in these matrices. We construct hierarchical low-rank approximations and perform matrix operations directly in these representations to reduce computational cost
\citep{HackbuschHmatrices2015,KarkulikMelenk2019,BoukaramTurkiyyahKeyes2019,h2opus}.

The variable-order field also provides a latent model for Bayesian hierarchical analysis of heterogeneous spatial data. Using this model for inference requires both an accurate finite element approximation and efficient likelihood evaluation. We address the first requirement by establishing explicit Hilbert--Schmidt convergence rates for the covariance operator. These rates quantify the covariance error introduced by the FE discretization and guide the choice of mesh resolution.
To address the computational requirement, we extend the low-rank methods developed for simulation to likelihood evaluation and parameter estimation. The dense FE stiffness matrix precludes direct use of the sparse Cholesky factorizations that underpin Gaussian Markov random field methods. Instead, we combine a posterior-precision formulation of the likelihood with tile low-rank Cholesky factorizations for the required log-determinants, and use these computations within a nested maximum likelihood scheme. The resulting cost per likelihood evaluation is quadratic (instead of cubic) in the number of FE degrees of freedom (DoF), with sub-quadratic memory, and linear in the number of observations.

FE approximation of constant-order fractional elliptic operators has been studied by \citet{BonitoLeiPasciak2019} and \citet{AinsworthGlusa2018}; the rational SPDE approach for Gaussian random fields with general (constant) smoothness was developed by \citet{BolinKirchner2020}. Convergence rates for the FE covariance approximations for constant-order Whittle--Mat\'ern fields were first established by \citet{CoxKirchner2020} for second-order elliptic operators with Dirichlet boundary conditions; a key observation there is that the covariance error converges at more than twice the rate of the pointwise field error. \citet{BolinSimasXiong2024} later proved convergence rates in the setting of Neumann boundary conditions via a combination of FE discretization and rational approximation of the fractional spectral power. We extend this analysis to the variable-order integral operator and establish similar rates in the Hilbert--Schmidt norm governed by $\us$, the fractional order corresponding to the minimum smoothness $\underline\nu = \min_{x\in \overline{\cG}}\nu(x)$ in the spatial domain of interest $\cG$. Here $\cG=\cD\cup\cD_t^c$ where $\cD\subset\R^d$ is the interior domain and $\cD_t^c$ the truncated exterior. The analysis requires three ingredients that have no direct analogue in the constant-order setting, namely a variable-order singularity decomposition near $\partial\cD$ \citep{AbelsGrubb2023}, weighted Bramble--Hilbert estimates on graded meshes \citep{BorthagarayNochetto2023}, and a Hilbert--Schmidt telescoping argument that uses the Weyl asymptotics of the eigenvalues to convert the doubled Aubin--Nitsche exponent into a convergence rate for the covariance operator \citep{CoxKirchner2020}.

The main contributions of this paper are as follows.
\begin{enumerate}[label=(\Roman*),leftmargin=*]
\item We prove a Hilbert--Schmidt covariance convergence bound on $\varsigma$-graded meshes for variable-order smoothness. Denoting by $\cC^{s(\cdot)}$ and $\cC^{s(\cdot)}_h$ the continuous and discrete covariance operators, we show that $
\|\cC^{s(\cdot)}-\cC^{s(\cdot)}_h\|_{\HS(L_2(\cG))} \;\le\; C_\varepsilon\, h^{\,\min(4\us-d/2,\,p+1)-\varepsilon},
$
where $\varepsilon>0$ and $p\ge1$ is the FE polynomial degree; the grading removes the boundary-regularity ceiling $\us+1/2$ of quasi-uniform meshes (\Cref{sec:main}).

\item We develop a scalable maximum likelihood method for the resulting latent Gaussian model, with cost per likelihood evaluation quadratic (instead of cubic) and memory sub-quadratic in the number of DoF and linear in the number of observations (\Cref{sec:scalable_max_like}).

\item We implement the integral-form variable-order Whittle--Mat\'ern methodology in general two-dimensional geometries to validate the theory numerically. We show convergence results on synthetic meshes and illustrate simulation on a coastal land--water geometry and inference using ERA5 skin temperature data over a continental-scale domain with eight regions, where the likelihood of $25{,}900$ observations is evaluated with $5.4\times10^4$ DoF (\Cref{sec:numerics}).

\end{enumerate}

The rest of the paper is organized as follows. \Cref{sec:prelim} introduces the variable-order integral operator, the finite element discretization with graded meshes, and the tile and hierarchical low-rank representations used.
\Cref{sec:main} proves the covariance convergence bound. \Cref{sec:scalable_max_like} develops the scalable likelihood evaluation and estimation. \Cref{sec:numerics} presents convergence tests, 2D simulations and the ERA5 application. \Cref{sec:conclusion} concludes. The appendices contain the technical ingredients of the proof of \Cref{thm:cov_bound_variable} and the remaining proofs, a validation of the estimation scheme on synthetic data, implementation details of the likelihood evaluation, additional figures of the sampling experiments, and details of the ERA5 experiment.

\section{Preliminaries}\label{sec:prelim}
\subsection{Notation}\label{sec:notation}
The following notations are used throughout the paper. 
The spatial dimension is $d\ge1$, and $\cG=\cD\cup\cD_t^c$ is the computational domain, where $\cD\subset\R^d$ is the interior domain, assumed to be bounded and Lipschitz, and where $\cD_t^c$ denotes the truncated exterior domain.
We write $L_2(\cG)$ for the space of square-integrable functions on~$\cG$, with inner product $\langle u,v\rangle_{L_2(\cG)}=\int_\cG u\bar v\,dx$ and norm $\|u\|_{L_2(\cG)}$, and $H^r(\cG)$ for the Sobolev space of order $r\ge 0$; negative-order spaces $H^{-r}(\cG)$ are defined by duality. For operators $T:X\to Y$ between Hilbert spaces, $\|T\|_{\LL(X,Y)}$ is the operator norm (we write $\|T\|_{\LL(X)}$ when $X=Y$), and
$\|T\|_{\HS(X,Y)}:=(\sum_j\|Te_j\|_Y^2)^{1/2}$
is the Hilbert--Schmidt (HS) norm with respect to any orthonormal basis $\{e_j\}$ of~$X$.
We use repeatedly the ideal property $\|ST\|_{\HS(X,Z)}\le\|S\|_{\LL(Y,Z)}\|T\|_{\HS(X,Y)}$. We write $B_r(x)\subset\R^d$ for the open Euclidean ball of radius $r$ centred at~$x$. We write $S'\Subset S$ when $\overline{S'}$ is compact and contained in the interior of~$S$.

\subsection{Integral form of the problem}\label{sec:integral_form}
We consider solving the following SPDE on $\mathcal{G}$:
\begin{equation}\label{eq:loc_frac_spde1}
\begin{aligned}
&&\tilde{A}_{s(\cdot)} u &= \frac{1}{\mu}\mathcal{W}, &&\text{ on }\mathcal{D}, &&\\
&&u &=  0, &&\text{ on }\mathcal{D}^c_t,&&
\end{aligned}
\end{equation} 
\begin{align}
\hspace{-0.5cm}\text{where}\qquad\qquad\quad\tilde{A}_{s(\cdot)} u &:= \left[\kappa^{2s(x)} + \mathcal{L}^{s(\cdot)}\right] \tilde{u}= \kappa^{2s(x)} u(x) +   \int_{\mathbb{R}^d} \frac{\tilde{w}_{-2s}(x,y)(\tilde{u}(x)-\tilde{u}(y))}{\|x-y\|^{d+2\beta(x,y)}} dy,
\end{align}
and $\tilde{u}$ is the zero extension of $u$ on $\mathbb{R}^d$.

The variable smoothness function $s:\overline{\cG}\to[\us,\os]$ is defined by $s(x):=(\nu(x)+d/2)/2$, where $\nu:\overline{\cG}\to[\underline{\nu},\overline{\nu}]$ is the continuous Mat\'ern smoothness, $\underline{\nu}:=\min\nu$, $\overline{\nu}:=\max\nu$. The constraint $0<\us\le\os<1$ is equivalent to $-d/2<\underline{\nu}\le\overline{\nu}<2-d/2$; positivity of the Mat\'ern smoothness, $\underline{\nu}>0$, corresponds to $\us>d/4$, which is the standing assumption of our covariance analysis.
We set $\beta(x,y):=\tfrac{s(x)+s(y)}{2}\in[\us,\os]$, and fix the inverse range and scaling parameters $\kappa>0$ and $\mu>0$. Throughout the analysis, $\kappa$ and $\mu$ are constants; the implementation and the experiments of \Cref{sec:numerics} also allow piecewise-constant $\kappa(x)$ and $\mu(x)$, which affects none of the algorithmic components.
Throughout, $\varepsilon$ denotes a generic small positive constant whose value may change from line to line.
The variable-order Bessel-type kernel $
\gamma(x,y)= \frac{1}{2}\frac{\tilde{w}_{-2s}(x,y)}{|x-y|^{d+2\beta(x,y)}}$ 
satisfies $\gamma(x,y)\sim c(\beta)\,|x-y|^{-(d+2\beta(x,y))}$ as $|x-y|\to0$
(see \citet{RuzayqatLeiBolin2026}), and defines the bilinear form
\begin{equation}\label{eq:bilinear-form}
\cA^{s(\cdot)}(u,v) := \iint_{\cG\times\cG}(u(x)-u(y))(v(x)-v(y))\gamma(x,y)\,dx\,dy + \int_\cD \kappa^{2s(x)}uv\,dx,
\end{equation}
\begin{align*}
\hspace{-0.55cm}\text{where} \qquad\qquad\tilde{w}_{-2s}(x,y):=\frac{2^{1-\frac{d}{2}+\beta(x,y)}}{\pi^{\frac{d}{2}} \left|\Gamma(-\beta(x,y))\right|}  \kappa^{\frac{d}{2}+\beta(x,y)}  \|x-y\|^{\frac{d}{2}+\beta(x,y)}   K_{\frac{d}{2}+\beta(x,y)}(\kappa \|x-y\|). 
\end{align*}
The energy seminorm is
$|v|_{\Vks}^2 := \iint_{\cG\times\cG}(v(x)-v(y))^2\gamma(x,y)\,dy\,dx$
and the energy norm is
$\|v\|_\Vks^2 := \|\kappa^{s(\cdot)}v\|_{L_2(\cG)}^2 + |v|_\Vks^2 = \cA^{s(\cdot)}(v,v)$.
The energy space is
$\Vks:=\{v\in L_2(\cG):\|v\|_\Vks<\infty\text{ and }v=0\text{ a.e.\ in }\cD_t^c\}$,
equipped with the norm $\|v\|_\Vks^2=\cA^{s(\cdot)}(v,v)$; this is a Hilbert space (see \citet[Theorem~3.1]{RuzayqatLeiBolin2026}).
By the Kato--Friedrichs representation theorem \citep[Theorem~VI.2.1]{Kato1995}, $\cA^{s(\cdot)}$ defines a positive self-adjoint operator~$A$ on $L_2(\cG)$ with $\Dom(A^{1/2})=\Vks$ and $\cA^{s(\cdot)}(u,v)=\langle A^{1/2}u,A^{1/2}v\rangle_{L_2(\cG)}$.

With the standard Gagliardo seminorms $|v|^2_{H^{r}(\cG)}:=\iint_{\cG\times\cG}(v(x)-v(y))^2|x-y|^{-d-2r}\,dy\,dx$, define the comparison forms $\cB_-(v,v):=|v|^2_{H^{\us}(\cG)}+\|v\|^2_{L_2(\cG)}$ and $\cB_+(v,v):=|v|^2_{H^{\os}(\cG)}+\|v\|^2_{L_2(\cG)}$. These satisfy, with constants $c_1',c_2'>0$,
\begin{equation}\label{eq:form_comparison}
c_1'\cB_-(v,v) \;\le\; \cA^{s(\cdot)}(v,v) \;\le\; c_2'\cB_+(v,v), \qquad \forall v\in \Vks;
\end{equation}
see \citet[Proposition~3.3]{RuzayqatLeiBolin2026}.

Let $(\lambda_j,\phi_j)_{j\ge1}$ be the eigenpairs of~$A$ with $A\phi_j=\lambda_j\phi_j$, $0<\lambda_1\le\lambda_2\le\cdots$ and $\{\phi_j\}$ orthonormal in $L_2(\cG)$.
By the form comparison, Courant--Fischer min-max, and Weyl asymptotics for fractional operators \citep{Grubb2023,Grubb2015}, there exist $C_{-},C_+>0$ such that for all $j$ large enough,
\begin{equation}\label{eq:eigenvalue_bounds}
C_- j^{2\us/d} \le \lambda_j \le C_+ j^{2\os/d}.
\end{equation}

For $\tau>0$, the fractional power $A^{-\tau}$ is defined spectrally by
$A^{-\tau}f:=\sum_{j\ge1}\lambda_j^{-\tau}\langle f,\phi_j\rangle\phi_j$.
The operator-adapted Sobolev space is
$\dot{H}_A^\sigma:=\{v\in L_2(\cG):\|v\|_{\dot{H}_A^\sigma}^2:=\sum_j\lambda_j^\sigma|\langle v,\phi_j\rangle|^2<\infty\}$;
in particular $\dot{H}_A^0=L_2(\cG)$, $\dot{H}_A^1=\Vks$, and $\dot{H}_A^2=\Dom(A)$.

For $\tau\in(0,1)$ the Balakrishnan integral representation \citep{Balakrishnan1960} reads
\begin{equation}\label{eq:Balakrishnan}
A^{-\tau} = \frac{\sin(\pi\tau)}{\pi}\int_0^\infty t^{-\tau}(tI+A)^{-1}\,dt.
\end{equation}

Let $\cW$ denote Gaussian white noise on~$\cG$ and set $\xi_j:=\cW(\phi_j)\stackrel{\rm i.i.d.}{\sim}N(0,1)$. The spectral solution of $Au=(1/\mu)\cW$, i.e.\ of the SPDE~\eqref{eq:loc_frac_spde1}, is $u=\mu^{-1}\sum_{j\ge1}\xi_j\lambda_j^{-1}\phi_j$, a centred Gaussian field with covariance kernel $
R(x,y)= (1/\mu^2)\sum_{j\ge1}\lambda_j^{-2}\phi_j(x)\phi_j(y),
$
the integral kernel of the covariance operator $(1/\mu^2)A^{-2}$.

\subsection{Finite element discretization and low rank representations}
\label{sec:discr}\label{sec:global_matrix}

Let $\cT_h$ be a shape-regular, quasi-uniform triangulation of~$\cG$ with mesh size $h>0$, and let
$\Vh\subset\Vks$ be the conforming finite element space of continuous piecewise polynomials of degree $p\ge1$ that vanish on~$\cD_t^c$, with $n_h:=\dim(\Vh)\lesssim h^{-d}$.
We write $\Pi_h:L_2(\cG)\to\Vh$ for the $L_2(\cG)$-orthogonal projection and define the discrete operator $A_h:\Vh\to\Vh$ by $\langle A_h u_h,v_h\rangle_{L_2(\cG)}=\cA^{s(\cdot)}(u_h,v_h)$.
Its eigenpairs are $(\lambda_{j,h},\phi_{j,h})_{j=1}^{n_h}$ with $0<\lambda_{1,h}\le\cdots\le\lambda_{n_h,h}$, and the discrete fractional power is $A_h^{-\tau}\Pi_h f=\sum_{j=1}^{n_h}\lambda_{j,h}^{-\tau}\langle f,\phi_{j,h}\rangle\phi_{j,h}$ for $f\in L_2(\cG)$.
The finite element approximation of the field is $u_h=\mu^{-1}\sum_{j=1}^{n_h}\xi_j\lambda_{j,h}^{-1}\phi_{j,h}$, i.e.\ the Galerkin solution of $\cA^{s(\cdot)}(u_h,v_h)=\mu^{-1}\cW(v_h)$ for all $v_h\in\Vh$, with covariance kernel $
R_h(x,y)=(1/\mu^2)\sum_{j=1}^{n_h}\lambda_{j,h}^{-2}\phi_{j,h}(x)\phi_{j,h}(y)$,
the integral kernel of $(1/\mu^2)A_h^{-2}\Pi_h$.

For $\varsigma\ge1$ we say that $\cT_h$ is $\varsigma$-graded toward $\partial\cD$ (the interface where the boundary singularity of $A^{-1}$ lives) if there exist constants $c_1,c_2>0$ such that, for every element $T\in\cT_h$,
\begin{equation}\label{eq:beta_graded}
c_1\,h\,\bigl(\widehat d_T\bigr)^{1-1/\varsigma}
\;\le\; h_T \;\le\;
c_2\,h\,\bigl(\widehat d_T\bigr)^{1-1/\varsigma},
\qquad \widehat d_T:=\frac{\dist(T,\partial\cD)\vee h_T}{\diam(\cD)},
\end{equation}
where $h_T:=\diam(T)$ and $h:=\max_{T\in\cT_h}h_T$.
For $\varsigma=1$ this reduces to the quasi-uniform case; for $\varsigma>1$, elements touching $\partial\cD$ have size $h_T\asymp h^\varsigma$, while elements in the bulk satisfy $h_T\asymp h$.
The optimal grading exponent for our setting is
\begin{equation}\label{eq:beta_star}
\varsigma^\star(\us):=\max\bigl(2(\alpha-\us),\,1\bigr),
\qquad \alpha:=\min(4\us-d/2,\,p+1).
\end{equation}
The exponent is dictated by the boundary layer $\dist(\cdot,\partial\cD)^{s_k}v$ of $A^{-1}$ with frozen order $s_k\ge\us$ \citep{Grubb2015,AbelsGrubb2023}. On a $\varsigma$-graded mesh, a weighted Bramble--Hilbert argument approximates it in the energy norm at rate $\min(\varsigma(s_k+\tfrac12-\us),\,p+1-\us)$, and reaching the target rate $\alpha$ after the Aubin--Nitsche doubling requires $\varsigma(s_k+\tfrac12-\us)\ge\alpha-\us$, which $\varsigma\ge2(\alpha-\us)$ guarantees. Note that $2(\alpha-\us)>1$ precisely when $\alpha>\us+\tfrac12$, i.e.\ when the quasi-uniform boundary ceiling binds \citep{AcostaBorthagarayHeuer2019,BorthagarayNochetto2023}; since only the values of $s$ on $\partial\cD$ matter, $2(\alpha-\us)$ may be sharpened to $(\alpha-\us)/(s_\partial+\tfrac12-\us)$ with $s_\partial:=\min_{\partial\cD}s$. The one-dimensional experiments of \Cref{sec:numerics} use the stronger grading $\varsigma=\alpha/\us\ge2(\alpha-\us)$, and the two-dimensional graded experiments use $\varsigma=2.4$, which satisfies $\varsigma\ge2(\alpha-\us)$ for both $\us=0.55$ ($2(\alpha-\us)=1.30$) and $\us=0.8$ ($2(\alpha-\us)=2.4$).

\begin{figure}[tbp]
\centering
\includegraphics[width=0.5\textwidth]{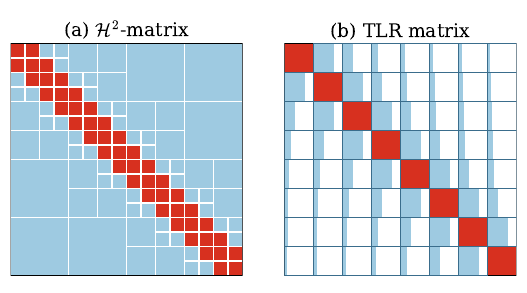}
\caption{(a) $\mathcal{H}^2$-matrix and (b) TLR matrix. In both figures, dense blocks are in red and low-rank blocks are in blue; also in (b), the width of the blue part of a tile indicates its rank.}
\label{fig:hmatrix_tlr}
\end{figure}

Having fixed the finite element space, we now describe how the discrete problem is assembled and solved at a cost that is linear in $N:=n_h$; see \citet{lei2023finite,LeiTurkiyyahKnio2025} for details. A direct assembly of the stiffness matrix $\underline{A}\in\R^{N\times N}$, $\underline{A}_{ij}=\cA^{s(\cdot)}(\psi_j,\psi_i)$ with $\{\psi_i\}$ the nodal basis of~$\Vh$, yields a dense matrix with $O(N^2)$ storage and $O(N^3)$ factorization cost. 
To avoid this polynomial cost, the Bessel-kernel part of~\eqref{eq:bilinear-form} is split  according to the spatial relation of the element pairs $(T,T')\in\cT_h\times\cT_h$, which gives the three-component form $\underline{A}=\underline{B}+\underline{K}+\underline{M}$. The near-field matrix $\underline{B}$ collects the pairs of touching elements (identical, or sharing a vertex or an edge); it is sparse, and its singular integrals are evaluated by modified Duffy transformations combined with a tensor-product Gaussian quadrature whose grading follows the order of the singularity of each element pair. The far-field off-diagonal matrix $\underline{K}$ collects the separated pairs of interior elements, for which the kernel $\gamma$ is smooth; it is built ab initio as an $\mathcal{H}^2$-matrix (a KD-tree cluster tree is used to hierarchically cluster the nodes)  
with block ranks bounded independently of~$N$, so that storage and matrix--vector products cost $O(N)$ (\Cref{fig:hmatrix_tlr}(a)). 
The far-field diagonal part reduces to a sparse weighted mass matrix $\underline{M}$ with density 
$
\rho_{\cT_h}(x)=\int_\cG\gamma_{\cT_h}(x,y)\,dy,
$
where $\gamma_{\cT_h}$ is a desingularized kernel. Evaluating $\rho_{\cT_h}$ at all quadrature points is an $N$-body problem, solved in $O(N)$ operations by a procedure akin to a fast multipole method. The costs of construction, storage, and matrix--vector products of the formally-dense discrete operator are therefore all linear. When $s$ and $\kappa$ are piecewise constant on regions, the kernel of an element pair depends on the regions of the two elements and jumps across region boundaries. Since a low-rank approximation is accurate only where the kernel is smooth, in the large experiment of \Cref{sec:ip_numerics} each low-rank block is split according to the regions of the elements it couples, and every part is approximated with the kernel of its pair of regions. The experiments of \Cref{sec:sampling_numerics_disks,sec:sampling_numerics_MA} are small enough to compute every entry of $\underline K$ and $\rho_{\cT_h}$ directly, with the kernel of the regions of each element pair, at $O(N^2)$ cost.

The linear system $\underline{A}\,\mathbf{u}=\mathbf{W}$ is solved by the conjugate gradient (CG) method, either without a preconditioner when the discretizations are of modest size (say, < $10^4$ DoF), or preconditioned with a V-cycle multilevel algorithm when the problems are large. In the latter case, the condition number of the multigrid-preconditioned system is bounded independently of problem size \citep{LeiTurkiyyahKnio2025} and the overall solution cost is asymptotically optimal.

When an explicit factorization of the operator is needed, a simpler TLR representation is used. In the TLR format the unknowns are ordered by the same KD-tree clustering as in the 
$\mathcal{H}^2$-matrix 
and the matrix is partitioned into $b \times b$ tiles (\Cref{fig:hmatrix_tlr}(b)). Diagonal tiles are stored densely and off-diagonal tiles as low-rank factorizations, compressed adaptively to a tolerance $\epsilon$. The TLR Cholesky factorization
\citep{BoukaramZampiniTurkiyyahKeyes2021} proceeds tile column by tile
column, compressing the Schur-complement updates by adaptive randomized approximation. With tile size $b \approx N^{1/2}$ and bounded tile ranks $q$, the Cholesky factor requires $O(N^{3/2})$ storage and the factorization $O(N^2)$ operations, compared with $N^2$ storage and $N^3/3$ operations for a dense representation. The log-determinant can be readily obtained from the TLR factor as the diagonal tiles of the factorization are ordinary dense Cholesky factors, and
$\log\det = 2\sum \log(\cdot)$ over their diagonal entries.

\section{Convergence of the Finite Element Discretization}\label{sec:main}

In this section we present two convergence results that underpin the numerical experiments of \Cref{sec:numerics}. The first, \Cref{prop:FEM_MS_rate_quoted}, concerns the strong $L_2$ approximation of the field $u$ solving the SPDE~\eqref{eq:loc_frac_spde1} by the finite element space; it was established in the companion analysis \citep{RuzayqatLeiBolin2026}, and we recall it here because our two-dimensional experiments in \Cref{sec:numerics} will be shown to verify it. The second, \Cref{thm:cov_bound_variable}, is the main theoretical contribution of the present paper. It gives a convergence rate for the finite element covariance kernel $R_h$ towards the true covariance $R$ in the $L_2(\cG\times\cG)$ norm. 

\subsection{Convergence of the finite element solution}\label{sec:conv_fem_sol}

We first recall the strong $L_2$ convergence rate of the finite element solution proved in the companion paper \citep{RuzayqatLeiBolin2026}. Let $u_h\in V_h$ denote the Galerkin finite element approximation, on a shape-regular Lagrange finite element space of degree $p\ge1$ with maximal mesh size $h$, of the solution $u=\mu^{-1}A^{-1}\cW$ of the SPDE~\eqref{eq:loc_frac_spde1}. The following result bounds the corresponding mean-square best-approximation error; it is the benchmark against which the self-convergence of the computed solutions $u_h$ is tested in \Cref{sec:conv_fem_numerics}.

\begin{proposition}\label{prop:FEM_MS_rate_quoted}
Under the standing hypotheses and $d\geq 2$, for any fixed $r$ with $0<r<2\us-\tfrac{d}{2}$ there exists a constant $C>0$, independent of $h$, such that the mean-square best-approximation error satisfies
\begin{equation}\label{eq:FEM_L2_error_quoted}
\Big(\mathbb E\inf_{v_h\in \Vh}\|u-v_h\|_{L_2(\mathcal G)}^2\Big)^{1/2}
\le C h^r.
\end{equation}
\end{proposition}

The threshold $r<2\us-\tfrac d2$ originates from the Sobolev regularity $u\in H^r(\cG)$ guaranteed in \citet{RuzayqatLeiBolin2026} for white-noise forcing when $d\geq 2$. When $d=1$ and $\us\le1/2$, $u$ also has the same regularity (for the case $d=1$ and $\us>1/2$ they obtained a slightly smaller upper bound than $2\us-1/2$ on the regularity); in practice the observed rate is often at least $2\us-\tfrac d2$, indicating that this minimal-regularity threshold is not sharp, and that increasing the polynomial degree $p$ beyond one yields no further improvement since $2\us-\tfrac d2<2$. The one-dimensional experiments of \citep{RuzayqatLeiBolin2026} confirm~\eqref{eq:FEM_L2_error_quoted}; in \Cref{sec:conv_fem_numerics} we verify that the observed self-convergence rate of our two-dimensional Galerkin solutions $u_h$ is consistent with this rate.

\subsection{Convergence of the finite element covariance kernel}\label{sec:conv_cov}

We now turn to the main theoretical result of the paper, which is the $L_2(\cG\times\cG)$ convergence of the finite element covariance kernel $R_h$ towards the true covariance $R$. In contrast to \Cref{prop:FEM_MS_rate_quoted}, this result was not addressed in \citet{RuzayqatLeiBolin2026}, and we prove it here.

\begin{theorem}\label{thm:cov_bound_variable}
Let $s:\overline{\cG}\to[\us,\os]\subset(0,1)$ satisfy the log-H\"older condition $|s(x)-s(y)|\log\bigl(e+1/|x-y|\bigr)\le C_{\log}$ for all $x,y\in\overline{\cG}$, let $\cD$ and $\cG$ be $C^\infty$ domains, and assume $\us>d/4$.
Let $\cT_h$ be $\varsigma$-graded toward $\partial\cD$ in the sense of~\eqref{eq:beta_graded} with $\varsigma\ge\varsigma^\star(\us)$. Then for every $\varepsilon>0$ and $h>0$ sufficiently small,
\begin{equation}\label{eq:var_bound_c}
\|R-R_h\|_{L_2(\cG\,\times\,\cG)} \;\le\; C_\varepsilon\,h^{\min(4\us-d/2,\,p+1)-\varepsilon}.
\end{equation}
\end{theorem}

\begin{remark}[Quasi-uniform meshes]\label{rem:quasi_uniform}
On a quasi-uniform mesh the same argument yields $\|R-R_h\|_{L_2(\cG\times\cG)}\le C_\varepsilon h^{\min(4\us-d/2,\,\us+1/2,\,p+1)-\varepsilon}$ for $\tfrac d4<\us\le\tfrac12$ and, under a localized Galerkin hypothesis, the interior rate $\min(2\underline s'-d/2+r_g,\,p+1)-\varepsilon$ on $\cD'\Subset\cD$, where $\underline s'=\min_{\overline{\cD'}}s$ and $r_g=\min(2\us,\us+\tfrac12)$. Both are provable but omitted for brevity; in practice graded meshes are more practical and remove the ceiling $\us+\tfrac12$ (\Cref{rem:graded_mechanism}).
\end{remark}

\begin{remark}\label{rem:hypotheses}
The hypotheses match the standing assumptions of \citet{RuzayqatLeiBolin2026}, under which the elliptic regularity result \Cref{prop:reg_variable} used in the proof is established. Several of the experiments in \Cref{sec:numerics} employ piecewise-constant smoothness functions, which are neither continuous nor log-H\"older, on polygonal or piecewise-smooth domains; these runs should be read as stress tests of the methodology outside the hypotheses. Replacing a discontinuous $s$ by a steep smooth (e.g.\ sigmoid) transition yields an order function covered by the theory, at the cost of a large constant $C_{\log}$; see the corresponding discussion in \citet{RuzayqatLeiBolin2026}.
\end{remark}

\begin{remark}\label{rem:graded_mechanism}
On a quasi-uniform mesh the rate in \Cref{rem:quasi_uniform} is governed by an Aubin--Nitsche duality argument that requires the dual problem $A v=g$ to satisfy a regularity shift of order $r_{\rm dual}$. Because of the $\mu$-transmission structure of $A$ \citep[Thms.~1.1,~4.6]{Grubb2015,AbelsGrubb2023}, the dual solution generically belongs only to $H^{\us+1/2-\varepsilon}(\cD)$, which forces $r_{\rm dual}\le \us+1/2$ and therefore the ceiling $h^{\us+1/2}$ in that bound; this is the same boundary-regularity ceiling identified for the constant-order integral fractional Laplacian on quasi-uniform meshes in \citet{AcostaBorthagaray2017}.
On a $\varsigma$-graded mesh satisfying~\eqref{eq:beta_graded} with $\varsigma\ge\varsigma^\star(\us)$, the boundary profile $\dist(\cdot,\partial\cD)^{\us}\in H^{\us+1/2-\varepsilon}(\cD)$ is approximated at the rate predicted by a weighted Bramble--Hilbert lemma, removing the duality bottleneck; cf.\ \citep{BorthagarayNochettoSalgado2019,BorthagarayNochetto2023}. 
\end{remark}

The proof of \Cref{thm:cov_bound_variable} relies on several technical ingredients, namely a Rayleigh--Ritz eigenvalue comparison (\Cref{lem:RR}), elliptic regularity (\Cref{prop:reg_variable}), continuous embeddings of $\dot{H}_A^\sigma$ into standard Sobolev spaces (\Cref{prop:norm_equiv_variable}), resolvent error estimates, and operator approximation estimates for fractional powers of~$A$ (\Cref{prop:spectral_basic} and \Cref{cor:general_tau}). To keep the exposition focused, the main auxiliary results are stated in \Cref{app:ingredients}, while their proofs, together with a few supporting lemmas, are deferred to \Cref{sec:supp_proofs}; here we present only the main argument.

\begin{proof}
Since $\|R-R_h\|_{L_2(\cG\times\cG)} = \mu^{-2}\|A^{-2}-A_h^{-2}\Pi_h\|_{\HS(L_2(\cG))}$, it suffices to bound the latter. Throughout, $\cT_h$ is $\varsigma$-graded toward $\partial\cD$ in the sense of~\eqref{eq:beta_graded} with $\varsigma\ge\varsigma^\star(\us)$. The argument is a Hilbert--Schmidt telescoping of $A^{-2}-A_h^{-2}\Pi_h$ into two products, each of which is estimated by pairing an operator-norm factor (a fractional-power approximation estimate) with a Hilbert--Schmidt factor (controlled by the Weyl bound~\eqref{eq:eigenvalue_bounds}). The grading enters only through the operator-norm factors, where it removes the boundary cap $h^{\us+1/2}$ of the quasi-uniform estimates of \Cref{app:ingredients} by supplying a graded interpolation estimate for the boundary layer.

The constant-order frozen decomposition~\eqref{eq:grubb_pointwise} of \citet{Grubb2015} extends to the variable-order operator $A$ via the $\mu(x)$-transmission theory of \citet[Thms.~6.9--6.10]{AbelsGrubb2023}, applied through a finite localization. We cover $\partial\cD$ by finitely many patches $U_1,\ldots,U_M$ centred at $x_k\in\partial\cD$, add an interior set $U_0\Subset\cD$ completing a cover of $\overline\cD$, and take a subordinate smooth partition of unity $\{\chi_k\}_{k=0}^M$; $M$ is independent of~$h$. With $s_k:=s(x_k)\ge\us$ and $u:=A^{-1}f$,
\begin{equation}\label{eq:var_decomposition_c}
u \;=\; \chi_0\,u\;+\;\sum_{k=1}^M\chi_k\bigl(\dist(x,\partial\cD)^{s_k}\,v_k(x)+w_k(x)\bigr),
\end{equation}
where $\chi_0u$ carries only interior elliptic regularity, $\dist(\cdot,\partial\cD)^{s_k}v_k$ is the singular layer on the patch $U_k$ with frozen order $s_k$, and $w_k$ is the regular remainder. For data $f\in H^\vartheta(\cG)$ with $\vartheta\in[0,2\us]$, the components satisfy $\chi_0u,\,w_k\in H^{2\us+\vartheta-\varepsilon}(\cD)$ and $v_k\in H^{s_k+\vartheta-\varepsilon}(U_k\cap\cD)$, with norms bounded by $C_\varepsilon\|f\|_{H^\vartheta(\cG)}$; moreover the layer possesses the weighted (Kufner-scale) regularity furnished by the transmission expansions of \citet[Thms.~4.6,~6.9--6.10]{AbelsGrubb2023}, which the graded interpolation estimates below exploit.

The graded-mesh gain enters through the following resolvent estimate, proved in \Cref{sec:supp_proofs}: for every $\vartheta\in[0,2\us]$, every $\varepsilon>0$, and $\varsigma\ge\varsigma^\star(\us)$,
\begin{equation}\label{eq:graded_resolvent}
\|A^{-1}-A_h^{-1}\Pi_h\|_{\LL(H^\vartheta(\cG),\,L_2(\cG))}\;\le\; C_\varepsilon\,h^{\min(2\us+\vartheta,\,\alpha)-\varepsilon},
\qquad \alpha=\min(4\us-d/2,\,p+1).
\end{equation}
Estimate~\eqref{eq:graded_resolvent} respects the data-regularity barrier where at $\vartheta=0$ the rate is $2\us-\varepsilon$, since the regular pieces $\chi_0u,w_k$ of~\eqref{eq:var_decomposition_c} lie only in $H^{2\us-\varepsilon}(\cD)$ and no mesh grading can improve on their interpolation error. What the grading removes is exclusively the boundary contribution where the quasi-uniform ceilings $\us+1/2$ (primal) and $r_g$ (dual) of \Cref{prop:spectral_basic} are replaced by $\alpha$ and $2\us$ respectively, because the singular layers $\dist(\cdot,\partial\cD)^{s_k}v_k$ are approximated in the energy norm at the graded rate $\min(\varsigma(s_k+\tfrac12-\us),\,p+1-\us)$ discussed below~\eqref{eq:beta_star}, which is at least $\alpha-\us$ when $\varsigma\ge\varsigma^\star(\us)$. The proof combines this layer estimate with the standard Scott--Zhang bound for the regular pieces, C\'ea's lemma, and Aubin--Nitsche doubling in which the dual solution is treated by the same decomposition with $L_2$ data.

Lifting~\eqref{eq:graded_resolvent} to fractional powers via the Balakrishnan integral~\eqref{eq:Balakrishnan} and the two-step iterate, exactly as in \Cref{prop:spectral_basic} and \Cref{cor:general_tau} with the quasi-uniform ceiling replaced by $\alpha$ (\Cref{sec:supp_proofs}), yields for $\tau\in(0,2]$ and $\vartheta\in[0,2\us]$
\begin{equation}\label{eq:graded_frac}
\|A^{-\tau}-A_h^{-\tau}\Pi_h\|_{\LL(H^\vartheta(\cG),\,L_2(\cG))}\;\le\; C_\varepsilon\,h^{\rho^{\rm gr}_{\tau}(\us,\vartheta)-\varepsilon},\qquad \rho^{\rm gr}_{\tau}(\us,\vartheta):=\min\!\bigl(\max(2\tau,2)\us+\vartheta,\;\alpha\bigr).
\end{equation}

Choose $\delta>0$ small, set $\varrho:=d/(4\us)+\delta\in(0,1)$ and $\tau:=2-\varrho\in(1,2)$, and split
\[
A^{-2}-A_h^{-2}\Pi_h \;=\; \underbrace{(A^{-\tau}-A_h^{-\tau}\Pi_h)A_h^{-\varrho}\Pi_h}_{\mathrm{I}}\;+\;\underbrace{A^{-\tau}\,(A^{-\varrho}-A_h^{-\varrho}\Pi_h)}_{\mathrm{II}}.
\]
For Term~I, by the HS ideal property and~\eqref{eq:graded_frac} at $\vartheta=0$, using $2\tau\us=4\us-d/2-2\delta\us\le\min(4\us,\alpha)$ and absorbing $\delta$-losses into $\varepsilon$, we have 
$$
\|\mathrm{I}\|_{\HS}\;\le\;\|A^{-\tau}-A_h^{-\tau}\Pi_h\|_{\LL(L_2(\cG))}\,\|A_h^{-\varrho}\Pi_h\|_{\HS}\;\le\; C_\varepsilon\,h^{\min(4\us-d/2,\,p+1)-\varepsilon};
$$
the HS factor is bounded uniformly in $h$ because $\|A_h^{-\varrho}\Pi_h\|_{\HS}^2\le\sum_j\lambda_j^{-2\varrho}$ by \Cref{lem:RR}, and $4\varrho\us/d=1+4\delta\us/d>1$ makes the sum finite by the lower Weyl bound~\eqref{eq:eigenvalue_bounds}.

For Term~II, write $E_\varrho:=A^{-\varrho}-A_h^{-\varrho}\Pi_h$ and factorize through $\dot{H}_A^{-\zeta}$, $\zeta\in[0,2]$, by the ideal property,
\begin{equation}\label{eq:term2_factoring}
\|A^{-\tau}E_\varrho\|_{\HS(L_2(\cG))}
\le \|A^{-\tau}\|_{\HS(\dot{H}_A^{-\zeta},L_2(\cG))}\cdot\|E_\varrho\|_{\LL(L_2(\cG),\dot{H}_A^{-\zeta})}.
\end{equation}
The first factor equals $(\sum_j\lambda_j^{\zeta-2\tau})^{1/2}$, which is finite whenever $\zeta<4-d/\us-2\delta$ by the lower Weyl bound; the constraint admits a positive $\zeta$ since $\us>d/4$. For the second factor, duality and self-adjointness of $E_\varrho$ reduce it to $\sup_{\|g\|_{\dot H_A^\zeta}=1}\|E_\varrho g\|_{L_2(\cG)}$. By \Cref{prop:norm_equiv_variable}, $g\in\dot H_A^\zeta$ implies $g\in H^{\vartheta}(\cG)$ with $\vartheta:=\zeta r_g/2-\varepsilon'\in[0,2\us]$, where $r_g=\min(2\us,\us+\tfrac12)$, so~\eqref{eq:graded_frac} with $\tau$ replaced by $\varrho$ gives $\|E_\varrho\|_{\LL(L_2(\cG),\dot{H}_A^{-\zeta})}\le C_\varepsilon\,h^{\min(2\us+\zeta r_g/2,\,\alpha)-\varepsilon}$. Choose $\zeta=\min(2,\,4-d/\us-3\delta)$. If $\zeta=2$, then $2\us+r_g=\min(4\us,\,3\us+\tfrac12)\ge4\us-d/2\ge\alpha$ because $\us<1\le\tfrac{1+d}{2}$; otherwise $r_g\ge\us$ gives $2\us+\zeta r_g/2\ge 2\us+\bigl(2-\tfrac{d}{2\us}\bigr)\us-\tfrac32\delta\us=4\us-d/2-\tfrac32\delta\us\ge\alpha-\tfrac32\delta\us$. Absorbing the $\delta$-loss into $\varepsilon$ yields $\|\mathrm{II}\|_{\HS}\le C_\varepsilon h^{\min(4\us-d/2,\,p+1)-\varepsilon}$.
Combining the two terms and dividing by $\mu^2$ gives~\eqref{eq:var_bound_c}.
\end{proof}

\section{Scalable maximum likelihood estimation}
\label{sec:scalable_max_like}
The discretization of \Cref{sec:discr} is not only a simulation
tool but, when combined with the hierarchical-matrix infrastructure, also makes it possible to evaluate the Gaussian likelihood of the latent field in sub-quadratic memory and quadratic time (instead of the cubic time of a dense factorization) in the number
of DoF $N$, and in linear complexity in the number of observations $n_o$. 

Let $\underline{A} \in \mathbb{R}^{N\times N}$ be the
stiffness matrix of \Cref{sec:global_matrix} and $\underline{M}$ the
finite-element mass matrix. Discretizing the white-noise-driven
SPDE~\eqref{eq:loc_frac_spde1} yields the Gaussian vector $\mathbf{u} \in
\mathbb{R}^N$ of nodal values with
$\mathbf{u} \sim \mathcal{N}\bigl(0,\, \underline{A}^{-1}\underline{M}\underline{A}^{-1}\bigr)$, the
discrete counterpart of the operator $A^{-2}$ analyzed in
\Cref{sec:main}. 

Suppose that we have $n_o$ observations at locations $x_1,\dots,x_{n_o} \in
\mathcal{D}$ in the domain and let $H_o \in \mathbb{R}^{n_o \times N}$ be the (sparse) observation matrix that maps nodal values to the $n_o$ observation locations through evaluation of the finite-element basis, and the
spatially varying marginal scale enters through
$D = \operatorname{diag}\bigl(\mu(x_i)^{-1}\bigr)$. A single replicate of
the data is modeled as
\begin{equation}\label{eq:obsmodel}
  y \;=\; D\,H_o \mathbf{u} + \mathbf{e}, \qquad
  \mathbf{e} \sim \mathcal{N}(0, \sigma_o^2 I_{n_o}),
\end{equation}
with measurement error independent across observation locations. Scaling the observations by $D$ is a modeling choice distinct from placing $\mu(x)^{-1}$ inside the SPDE forcing; the two coincide only when $\mu$ is constant. The marginal covariance of $y$ is the $n_o \times n_o$ matrix
\begin{equation}\label{eq:margcov}
  C(\theta) \;=\; \widetilde{H}\, \underline{A}^{-1}\underline{M}\underline{A}^{-1} \widetilde{H}^\top + \sigma_o^2 I_{n_o},
  \qquad \widetilde{H} := D H_o .
\end{equation}
We report the noise level through the dimensionless relative nugget
$\eta := \sigma_o^2 / \overline{\mu^{-2}}$, where
$\overline{\mu^{-2}} := \tfrac{1}{n_o}\sum_{i=1}^{n_o} \mu(x_i)^{-2}$.
Given $n_r$ replicates $\{y^{(k)}\}_{k=1}^{n_r}$ with zero mean under the
model, the log-likelihood is
\begin{equation}\label{eq:loglik}
  \ell(\theta) \;=\; -\frac{n_r}{2}\Bigl[\, n_o \log(2\pi)
  \;+\; \log\det C(\theta)
  \;+\; \frac{1}{n_r}\sum_{k=1}^{n_r} \bigl(y^{(k)}\bigr)^\top C^{-1}(\theta)\, y^{(k)} \Bigr].
\end{equation}
In \Cref{sec:ip_numerics} the nugget depends on the region, with $\mathbf e\sim\mathcal{N}(0,\Sigma)$ and $\Sigma=\operatorname{diag}(\sigma_{o,r(i)}^2)$, and the computations below apply with $\sigma_o^{-2}\underline P$ replaced by $H_o^\top D\Sigma^{-1}DH_o$ and $n_o\log\sigma_o^2$ by $\log\det\Sigma$.

A direct evaluation of \eqref{eq:loglik} assembles
$\underline{R} := H_o \underline{A}^{-1}\underline{M}\underline{A}^{-1}H_o^\top$ column by column. Solving
$\underline{A} z_i = h_i$ for the $n_o$ columns $h_i$ of $H_o^\top$, and then
$\underline{A} g_i = \underline{M} z_i$, gives the $i$-th column of $\underline{R}$ as $H_o g_i$; with the
multigrid-preconditioned solver this
costs $O(n_o N)$, after which a Cholesky factorization of $C$ costs
$O(n_o^3)$ and each quadratic form $O(n_o^2)$. This route is adequate when
$n_o \ll N$, but its cost is cubic in $n_o$, whereas in the applications we
target the observations are gridded and dense, with $n_o$ and $N$ of
comparable size. This section develops an evaluation of \eqref{eq:loglik}
that eliminates the cubic bottleneck by working with the posterior
precision matrix instead of $C$, and computes the two required
log-determinants with tile low-rank (TLR) Cholesky factorizations \citep{BoukaramZampiniTurkiyyahKeyes2021} (\Cref{sec:discr}). 

\subsection{Likelihood evaluation}
Throughout this section the mass matrix is lumped,
$\underline{M} = \operatorname{diag}(m_1, \dots, m_N)$ with $m_i$ the row sums of the mass matrix. This is a standard simplification for $p = 1$ elements in SPDE-based models.
The prior precision of $\mathbf{u}$ and the posterior precision given $y$
are then
\begin{equation}\label{eq:Qpost}
  \underline{Q} \;:=\; \underline{A}\underline{M}^{-1}\underline{A}, \qquad
  \underline{Q}_{\mathrm{post}} \;:=\; \underline{Q} + \sigma_o^{-2}\, \underline{P}, \qquad
  \underline{P} := \widetilde{H}^\top \widetilde{H} = H_o^\top D^2 H_o .
\end{equation}
Because each row of $H_o$ has a bounded number of nonzeros,
the sparsity pattern of $\underline{P}$ is contained in the finite-element
connectivity pattern. Its number of nonzeros is $O(N)$ regardless of
$n_o$, and its assembly costs $O(n_o)$. Neither $\underline{Q}$ nor
$\underline{Q}_{\mathrm{post}}$ is ever formed as a dense matrix. Both admit exact
$O(N)$ matrix--vector products, each costing two products with the compressed $\underline{A}$ and diagonal scalings. The standard identities (see,
e.g., \citealp[Ch.~18]{Harville1997})
\begin{align}
  \log\det C
  &= n_o \log \sigma_o^2 + \log\det \underline{Q}_{\mathrm{post}} - \log\det \underline{Q},
  \label{eq:detid}\\
  y^\top C^{-1} y
  &= \sigma_o^{-2}\, y^\top \bigl( y - \widetilde{H}\, \widehat{m}\bigr), \qquad
  \widehat{m} := \sigma_o^{-2}\, \underline{Q}_{\mathrm{post}}^{-1} \widetilde{H}^\top y,
  \label{eq:woodbury}
\end{align}
rewrite \eqref{eq:loglik} in terms of $N \times N$ objects and the
data enter only through the sufficient statistics $\underline{P}$,
$\widetilde{H}^\top y^{(k)}$ and $\|y^{(k)}\|^2$, computable in a single
$O(n_r\, n_o)$ preprocessing step. In the Gaussian Markov random field
setting of \citet{LindgrenRueLindstrom2011},
\eqref{eq:detid}--\eqref{eq:woodbury} yield scalable inference because
$\underline{Q}_{\mathrm{post}}$ is sparse and a sparse Cholesky factorization
delivers both the determinant and the solves. Here $\underline{A}$ is the stiffness
matrix of a nonlocal variable-order operator and is dense, so sparse
factorizations are unavailable and hierarchical low-rank factorizations take
their place. Since the lumped mass is diagonal,
\begin{equation}\label{eq:logdetQ}
  \log\det \underline{Q} \;=\; 2\log\det \underline{A} \;-\; \sum_{i=1}^N \log m_i ,
\end{equation}
so the entire evaluation of \eqref{eq:loglik} reduces to two tasks, namely the
log-determinant of $\underline{A}$, and the log-determinant of, and solves with,
$\underline{Q}_{\mathrm{post}}$.
Both tasks are handled by TLR Cholesky factorizations (\Cref{sec:discr}). 
The TLR representations of the two matrices are constructed in two different ways:
\begin{enumerate}
\item[(i)] Entries of
$\underline{A} = \underline{B} + \underline{K} + \widetilde{\underline{M}}$ are directly available, where $\underline{B}$ and $\widetilde{\underline{M}}$ are sparse, and entries of $\underline{K}$ are evaluated by the
same desingularized-kernel quadrature used in
\Cref{sec:discr}. The TLR Cholesky factorization works on these tiles directly and compresses each updated off-diagonal tile to the tolerance
$\epsilon$. One factorization of $\underline{A}$ is needed per proposal of the shape
parameters $\theta_{\mathrm{s}}$, giving $\log\det \underline{Q}$
via~\eqref{eq:logdetQ}.
\item[(ii)] Entries of $\underline{Q}_{\mathrm{post}}$ are not
cheaply accessible. Its matrix--vector products, however, are exact and
cost $O(N)$, and in the flat tile format sampling is trivially structured, since
applying $\underline{Q}_{\mathrm{post}}$ to vectors supported on one block column of
the partition returns exactly the tiles of that block column, with no
interference.
Algorithm~\ref{alg:qpost} assembles the TLR representation from a single
batched sketching pass. The low-rank tiles are recovered from the sketches
of block columns $i$ and $j$ using the symmetry of $\underline{Q}_{\mathrm{post}}$,
and the dense diagonal tiles are computed deterministically from the TLR
form of $\underline{A}$ already built in (i), by restricting the product
$\underline{A}\underline{M}^{-1}\underline{A}$ to diagonal output tiles. Sampling all $N/b$ block columns
with $q_0 + p_{\mathrm{os}}$ vectors each costs $O(N^2 / b)$ operations, and the diagonal tiles, each a product of dense $b\times b$ tiles plus $N/b-1$ low-rank terms, cost $O(Nb^2+N^2)$, the order of the TLR Cholesky factorization that follows. Holding the sketch seeds fixed across evaluations makes the assembled $\underline{Q}_{\mathrm{post}}$, and
hence $\ell(\theta)$, a smooth deterministic function of $\theta$.
\end{enumerate}

\begin{algorithm}[tbp]
\caption{TLR assembly of $\underline{Q}_{\mathrm{post}}$ from exact matrix--vector
products. All subscripts refer to the $b \times b$ tile partition. Here
$(\underline{Q}_{\mathrm{post}})_{ij}$, $\underline{A}_{\gamma j}$ and $\underline{P}_{jj}$ denote
tiles, and $\underline{M}_{\gamma\gamma}$ the corresponding diagonal block of the
lumped mass, and $E_j \in \mathbb{R}^{N \times b}$ the columns of the
identity matrix corresponding to the indices of tile $j$, so that
$E_j \Omega_j$ is zero outside tile $j$ and $Y^{(j)}_i = E_i^\top Y^{(j)}$
is the row block of $Y^{(j)}$ on tile $i$. $\operatorname{orth}(\cdot)$ denotes an orthonormal basis for the column
space of its argument, computed by column-pivoted QR truncated at the
tolerance $\epsilon$, which determines the tile rank $q_{ij} \le q_0 + p_{\mathrm{os}}$.}\label{alg:qpost}
\begin{algorithmic}[1]
\Require $\mathcal{H}^2$ form of $\underline{A}$; lumped mass $\underline{M}$; sparse $\underline{P}$;
$\sigma_o^2$; TLR form of $\underline{A}$ from step (i); tile size $b$
($N_b := N/b$ tiles); initial rank $q_0$; oversampling $p_{\mathrm{os}}$; tolerance
$\epsilon$; fixed sketch seeds
\State define $q(V) := \underline{A} \underline{M}^{-1} \underline{A} V + \sigma_o^{-2}\, \underline{P} V$
  \Comment{exact; two $\mathcal{H}^2$ products $+$ scalings, $O(N)$/column}
\For{$j = 1, \dots, N_b$}
  \Comment{sketch all block columns, batched}
  \State draw Gaussian $\Omega_j \in \mathbb{R}^{b \times (q_0+p_{\mathrm{os}})}$
    (fixed seed)
    \State $Y^{(j)} \gets q\bigl(E_j\, \Omega_j\bigr)$
  \Comment{row block $i$ of $Y^{(j)}$ is $(\underline{Q}_{\mathrm{post}})_{ij}
    \Omega_j$}
\EndFor
\For{$j = 1, \dots, N_b$}
  \Comment{dense diagonal tiles, deterministic from TLR-$\underline{A}$}
  \State $(\underline{Q}_{\mathrm{post}})_{jj} \gets \sum_{\gamma=1}^{N_b}
    \underline{A}_{\gamma j}^\top\, \underline{M}_{\gamma\gamma}^{-1}\, \underline{A}_{\gamma j}
    \;+\; \sigma_o^{-2}\, \underline{P}_{jj}$
  \Comment{$O(b^3)$ for $\gamma=j$, $O(b^2q)$ for each $\gamma\ne j$}
\EndFor
\For{each tile $(i,j)$ with $i > j$}
  \Comment{low-rank tiles, one-pass two-sided reconstruction}
  \State $W \gets \operatorname{orth}\bigl(Y^{(j)}_i\bigr)$
  \Comment{range basis of $(\underline{Q}_{\mathrm{post}})_{ij}$}
  \State $Z \gets Y^{(i)}_j \bigl(W^\top \Omega_i\bigr)^{\dagger}$
  \Comment{by symmetry $Y^{(i)}_j = (\underline{Q}_{\mathrm{post}})_{ij}^\top
    \Omega_i$}
  \State $(\underline{Q}_{\mathrm{post}})_{ij} \gets W Z^\top$; add entries of
    $\sigma_o^{-2}\underline{P}$ in tile $(i,j)$; recompress to $\epsilon$
\EndFor
\State adaptive rank: estimate per-tile residuals from the $p_{\mathrm{os}}$
  oversamples; augment the sketch of any block column whose tiles exceed
  $\epsilon$ and redo lines 6--13 there
\State \Return TLR $\underline{Q}_{\mathrm{post}}$
\Comment{input to the TLR Cholesky factorization for $\log\det$ and solves}
\end{algorithmic}
\end{algorithm}

The factor of $\underline{Q}_{\mathrm{post}}$ provides direct triangular solves for
the posterior means $\widehat{m}$ in \eqref{eq:woodbury}. Because exact
products with $\underline{Q}_{\mathrm{post}}$ are available independently of the
factorization, each solve is refined to arbitrary accuracy by a few steps
of iterative refinement (equivalently, CG preconditioned by the TLR
factor), so the compression tolerance affects only the log-determinant
term, not the quadratic forms.

With tile size $b \approx N^{1/2}$ and bounded tile ranks, TLR storage is
$O(N^{3/2})$ \citep{BoukaramZampiniTurkiyyahKeyes2021} and a factorization costs $O(N^2)$ operations (\Cref{sec:discr}). The tile ranks of
$\underline{A}$ and $\underline{Q}_{\mathrm{post}}$ are governed by the same off-diagonal
kernel smoothness that underlies the $\mathcal{H}^2$ compression of
\Cref{sec:discr} and grow only slowly with the tile size.
One likelihood evaluation therefore costs
\begin{equation}\label{eq:cost}
  \underbrace{{O\bigl(N^{2}\bigr)}}_{\substack{\text{TLR sampling
  and factorization}\\ \text{of $\underline{A}$ and $\underline{Q}_{\mathrm{post}}$}}}
  \;+\;
  \underbrace{O\bigl(n_r\, N^{3/2}\bigr)}_{\substack{\text{triangular
  solves for the}\\ \text{quadratic forms}}}
  \;+\;
  \underbrace{O\bigl(n_r\, n_o\bigr)}_{\substack{\text{data statistics,}\\
  \text{once}}},
\end{equation}
quadratic in $N$ and linear in $n_o$ and $n_r$. Our implementation uses tiles of size $b=512$ and forms the Schur update of each block column by one dense matrix product. This costs $O(qN^3/b)$ operations instead of $O(N^2)$ but runs in large BLAS-3 calls, and for $N\approx5\times10^4$ a factorization takes $5$ to $8$\,s on $64$ cores, against $30$\,s for a dense Cholesky factorization (\Cref{sec:supp_implementation}).

\subsection{Nested maximum likelihood estimation}
\label{subsec:nest_max_like}
We collect all unknown parameters in a vector $\theta=(\theta_{\mathrm s},\theta_{\mathrm c})$ and separate them by the way they enter the model. The shape parameters $\theta_{\mathrm s}$ are those that determine the spatially varying coefficients of the SPDE, namely the smoothness field $s(x)$ and the inverse range field $\kappa(x)$, and hence the operator $\underline A=\underline A(\theta_{\mathrm s})$; in many applications $s(x)$ and $\kappa(x)$ are taken piecewise constant on a small number of subdomains, so $\theta_{\mathrm s}$ is low dimensional. The remaining parameters are collected in $\theta_{\mathrm c}$. The maximum-likelihood estimator $\hat\theta =\operatorname*{arg\,max}_{\theta}\ell(\theta)$ is computed numerically, since $\ell$ is nonlinear in $\theta$.

We exploit this separation through a nested scheme. Both levels use the derivative-free, bound-constrained trust-region method BOBYQA \citep{Powell2009BOBYQA,CartisFialaMarteauRoberts2019}. The outer maximization runs over the shape parameters $\theta_{\mathrm s}$ and, for each proposed $\theta_{\mathrm s}$, an inner maximization over $\theta_{\mathrm c}$ is warm-started at the inner optimum of the previous proposal. For piecewise constant $\mu$ the overall scale is profiled out in closed form, and the inner search then runs only over the scale ratios between the regions and the relative nuggets. 

The exploration of the low-dimensional shape space $\theta_{\mathrm{s}}$ triggers, per proposal,
one assembly and TLR factorization of $\underline{A}(\theta_{\mathrm{s}})$ 
which fixes $\log\det \underline{Q}$ for the entire inner maximization. Each inner
evaluation over $\theta_{\mathrm{c}} = (\{\mu_j\}, \sigma_o^2)$ updates the
sparse matrix $\underline{P} = \sum_j \mu_j^{-2}\, \underline{P}_j$ (with
$\underline{P}_j := H_o^\top \operatorname{diag}(\mathbf{1}_j) H_o$ assembled once)
and the cached data statistics
$\widetilde{H}^\top y^{(k)} = \sum_j \mu_j^{-1}\, H_o^\top(\mathbf{1}_j \circ
y^{(k)})$ at $O(N + n_o)$ cost, and then samples and factorizes
$\underline{Q}_{\mathrm{post}}(\theta)$. The factorization of
$\underline{Q}_{\mathrm{post}}$ is thus the one operation inside the inner loop;
since $\theta_{\mathrm{c}}$ is low dimensional, the inner maximizations
require only a modest number of evaluations, and the per-evaluation cost
\eqref{eq:cost} applies uniformly.

\begin{remark}\label{rem:tolerance}
The factorization tolerance $\epsilon$ enters $\ell(\theta)$ as a
controllable bias of the same status as the $\mathcal{H}^2$ compression
tolerance already present in the matrix--vector products of \Cref{sec:discr}. For the log-determinant the first-order
perturbation bound is
$|\Delta \log\det \underline{Q}_{\mathrm{post}}| \le
\|\underline{Q}_{\mathrm{post}}^{-1}\|\,\|\Delta \underline{Q}_{\mathrm{post}}\|_* \lesssim
N \epsilon\, \kappa(\underline{Q}_{\mathrm{post}})$, and
$\kappa(\underline{Q}_{\mathrm{post}})$ grows like $\eta^{-1}$ once the data term
$\sigma_o^{-2}\underline{P}$ dominates the operator part. In the smooth-data regime
the tolerance should therefore be tightened proportionally to the nugget,
$\epsilon \propto \eta$; the adaptive rank selection makes this a
logarithmic increase in cost. Since \eqref{eq:detid} evaluates the likelihood as a
difference of two large determinants, this tolerance coupling is intrinsic
to the approach. For extreme nuggets ($\eta$ near machine
precision) the difference can instead be evaluated by an exact algebraic
cancellation of the common terms in \eqref{eq:detid}, at the price of
additional structural assumptions, which we do not pursue here.
\end{remark}

\begin{remark}\label{rem:variants}
When $n_o \ll N$, the collocation evaluation described at the beginning of
this section, with column-wise assembly at $O(n_o N)$ cost, remains the
method of choice.  Finally, prediction is free of determinants, that is, the
posterior mean at the fitted $\widehat{\theta}$ is
$\widehat{m}$ from \eqref{eq:woodbury}, computed by TLR-preconditioned
iterative refinement on any mesh, including locally refined prediction
meshes.
\end{remark}

\section{Numerical Illustration}
\label{sec:numerics}

In this section we present numerical experiments that verify our convergence theory and illustrate the sampling framework on three families of test geometries, namely a square domain with a piecewise-constant smoothness interface, a pair of concentric disks, and a multiply-connected domain mimicking a coastal land--water geography. Finally, we fit the latent Gaussian model to ERA5 data over a continental-scale domain with eight regions, estimating a multi-step smoothness function $\nu(x)$, inverse range parameter $\kappa$, scaling parameter $\mu$, and measurement noise variance.

\subsection{Convergence Rates}
\label{sec:conv_numerics}

We verify the two convergence results of \Cref{sec:main}. Throughout, we set $\kappa=0.7$, $\mu=1$, and use piecewise-linear finite elements ($p=1$). FE-solution tests use multigrid-preconditioned CG, and covariance tests dense linear algebra. In 2D, the graded meshes are generated with Gmsh \citep{GeuzaineRemacle2009} and the quasi-uniform meshes with deal.II.
Since the exact solution and covariance are unavailable, we assess the rates by self-convergence, comparing successively refined discrete solutions with one another \citep{Roache1998}. The estimated self-convergence rate for the FE solution is
$\hat{r}_{u}:=\log(e_{\ell-1}^u/e_\ell^u)/\log(h_{\ell-1}/h_\ell)$,
where $h_\ell$ is the bulk mesh size $h$ of~\eqref{eq:beta_graded} at level $\ell$, and
\[
e_{\ell}^u
=
\E\Big[\bigl\| \mathbf{u}_\ell - P_{\ell-1}^{\ell}\, \mathbf{u}_{\ell-1} \bigr\|_{\underline{M}_{\ell}}^2 \Big]^{1/2}
=
\Big[
\frac{1}{m}\sum_{i=1}^m
\big(\mathbf{u}_\ell^{(i)} - P_{\ell-1}^{\ell} \mathbf{u}_{\ell-1}^{(i)}\big)^\top
\underline{M}_\ell
\big(\mathbf{u}_\ell^{(i)} - P_{\ell-1}^{\ell} \mathbf{u}_{\ell-1}^{(i)}\big)
\Big]^{1/2},
\]
where $\mathbf{u}_\ell^{(i)}$ is the nodal vector of the $i$-th sample at level $\ell$, $P_{\ell-1}^{\ell}$ is the FE interpolation from the coarse to the fine space, and $\underline{M}_\ell$ is the mass matrix at level $\ell$. Let $\underline{C}_\ell=\mu^{-2}\underline{A}_\ell^{-1}\underline{M}_\ell\underline{A}_\ell^{-\top}$ be the covariance matrix at level $\ell$, define $\Delta\underline{C}_{\ell}:=\underline{C}_{\ell} - P_{\ell-1}^{\ell}\,\underline{C}_{\ell-1}\,(P_{\ell-1}^{\ell})^{\top}$, and let $\underline{M}_{\ell}=L_{\ell}L_{\ell}^{\top}$. Then the mass-weighted Hilbert--Schmidt error of the covariance is $
e^C_\ell
:=\|L_\ell^\top\, \Delta\underline{C}_{\ell}\, L_\ell\|_F=
\Big(
\operatorname{tr}\!\big(
\underline{M}_{\ell}\Delta\underline{C}_{\ell}
\underline{M}_{\ell}\Delta\underline{C}_{\ell}
\big)
\Big)^{1/2}$,
and the estimated convergence rate for the covariance is $\hat{r}_{C}:=\log(e_{\ell-1}^C/e_\ell^C)/\log(h_{\ell-1}/h_\ell)$. On quasi-uniform meshes we take $h_\ell=N_\ell^{-1/d}$, with $N_\ell$ the number of DoF; this proxy fails on $\varsigma$-graded meshes with $\varsigma>2$ in 2D, where $N_\ell\asymp h_\ell^{-\varsigma}$.

\subsubsection{Convergence of the FE solution in 2D}
\label{sec:conv_fem_numerics}

The $L_2$ convergence of the FE solution $u_h$ in one dimension was demonstrated in~\citep{RuzayqatLeiBolin2026}; here we verify \Cref{prop:FEM_MS_rate_quoted} in two dimensions. We use a quasi-uniform mesh on the square $\cG = (-2,2)^2$ with interior domain the unit square $\cD=(-1,1)^2$ to compute the FE solution self-convergence rate for each triple of consecutive levels from $1$ to $5$ (from 1,024 cells and 545 DoF to 262,144 cells and 131,585 DoF; \Cref{fig:graded_mesh_disks}(a),(c)). We use $m=250$ independent samples. We verify the result using two functions of $s(x)$. The first is a piecewise-constant function where $s(x)$ is $0.75$ on the left rectangle $-2 \le x_1 \leq 0$ and $0.9$ on the right rectangle $ 0< x_1 \le 2$ creating a sharp vertical interface at $x_1 = 0$ between a rougher left half and a smoother right half. 
The self-convergence rate, computed from three consecutive refinement levels, is estimated to be 0.5 as the mesh is refined. 
This is exactly the expected theoretical convergence rate $2\us-d/2=0.5$. 
The second case is a Gaussian function $s(x_1,x_2)= 0.6 + 0.3\left(e^{-2.78x_1^2}-e^{-11.11}\right)\left(e^{-2.78x_2^2}-e^{-11.11}\right)$ when $|x_1|\le 2,\ |x_2|\le 2$, with a maximum of $\sim 0.9$ and a minimum on $\overline{\cD}$ of $\sim 0.601$, attained at the corners of $\cD$. As the mesh is refined, the estimated convergence rate is 0.26, approaching its expected theoretical rate $2\us-d/2\approx0.202$.

\subsubsection{Convergence of the FE covariance kernel in one and two dimensions}
\label{sec:conv_cov_numerics}

We now verify \Cref{thm:cov_bound_variable} by computing the self-convergence rate $\hat{r}_C$. In 1D we verify the graded-mesh rate~\eqref{eq:var_bound_c} and, for comparison, the quasi-uniform rate of \Cref{rem:quasi_uniform}; in 2D we verify~\eqref{eq:var_bound_c}.

\smallskip
\noindent\textbf{One-dimensional experiments.}
We consider $\cG=(-4,4)$ with interior domain $\cD=(-3,3)$, and a bump function $s(x)=\us
+ (\os-\us) ( e^{-x^2} - e^{-9}) / (1 - e^{-9}) $ for $|x| \leq 3$ and $s(x)=\us$ for $|x|>3$,
and report results on both a uniform mesh and a graded mesh with $\varsigma=\min(4\us-1/2,\,2)/\us=\alpha/\us\ge\varsigma^\star(\us)$. In order to compute the self-convergence rate $\hat{r}_C$ we solve on three consecutive levels 7, 8 and 9 (uniform mesh: 1,024 to 4,096 cells; graded meshes: 2,390 to 12,972 cells). We fix $\os = 0.85$ and vary $\us$. On the uniform mesh we take $\us\in \{0.3,0.45\}$, the range in which the quasi-uniform bound of \Cref{rem:quasi_uniform} applies. When $\us = 0.3$ the predicted rate is $4\times 0.3-0.5=0.7$ and what we obtained is $0.73$, and when $\us = 0.45$ the predicted rate is $0.45+0.5=0.95$ and what we obtained is $0.96$. On the graded mesh, \eqref{eq:var_bound_c} predicts a rate $\min(4\us-0.5,\,2)$; when $\us = 0.3$ we obtain a rate of $0.725$ (the expected is 0.7), when $\us=0.6$ we obtain a  rate of $1.91$ (the expected is 1.9) and when $\us = 0.7$ we obtain a rate of $2.05$ (the expected is 2).

\begin{figure}[tbp]
  \centering
  \includegraphics[width=0.75\textwidth]{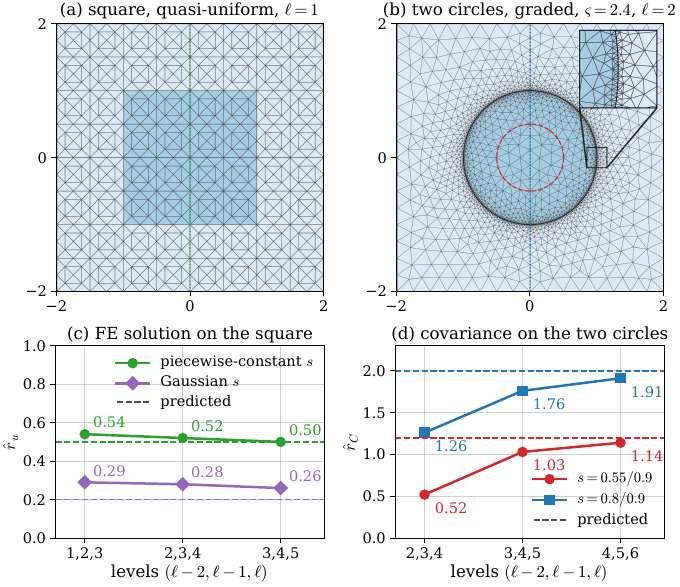}
  \caption{(a) Quasi-uniform mesh, $\ell=1$, $\cD$ shaded; dotted: jump of the piecewise-constant $s$. (b) Graded mesh, $\varsigma=2.4$, $\ell=2$, with a zoom near $(1,0)$; $s$ jumps on the dashed circle (red in (d)) or the dotted line (blue in (d)). (c) $\hat r_u$. (d) $\hat r_C$.}\label{fig:graded_mesh_disks}
\end{figure}

\smallskip
\noindent\textbf{Two-dimensional experiments.}
In $d=2$, the minimum of $s(x)$ should be strictly larger than 0.5, and we verify the graded-mesh rate~\eqref{eq:var_bound_c} of \Cref{thm:cov_bound_variable}. We consider an interior domain a disk $\cD=B_{1}(0)$ inside $\cG=(-2,2)^2$ with $s(x)=0.55$ in the circle $B_{0.5}(0)$ and $s(x)=0.9$ in $B_{1}(0)\setminus B_{0.5}(0)$. We use a mesh graded towards the boundary of $\cD$ with $\varsigma=2.4$ (\Cref{fig:graded_mesh_disks}(b)), refined by a factor $\sqrt2$ per level, $h_\ell=2^{-1-\ell/2}$ for $\ell=2,\dots,6$ (from 4,386 cells and 2,226 DoF to 146,752 cells and 73,505 DoF), and report $\hat r_C$ for each triple of consecutive levels (\Cref{fig:graded_mesh_disks}(d)). Since $\us = 0.55$, the expected rate is $\min(4\us-1, 2)=1.2$, and the observed rate approaches it as the mesh is refined (at the triple of 4,5,6 we have the rate $1.14$). Next, we set $s$ to be $0.8$ in the left rectangle $-2 \le x_1 \leq 0$; here $\varsigma^\star(0.8)=2(2-0.8)=2.4$, the expected convergence rate is $2$, and the observed rate at the triple of 4,5,6 is $1.91$.

\subsection{Sampling in 2D}
\label{sec:sampling_numerics}

\subsubsection{Test in the square domain}
\label{sec:sampling_numerics_sq}

\begin{figure}[tbp]
  \centering
  \includegraphics[width=0.7\textwidth]{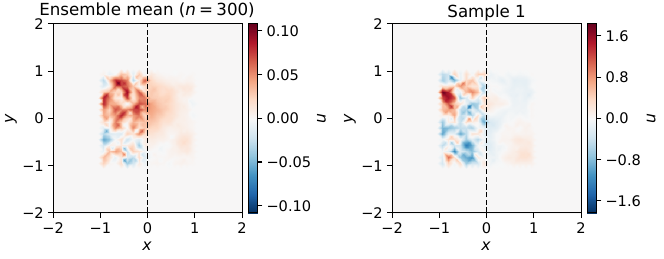}
  \caption{Square domain. Ensemble mean of $300$ samples (left) and the first sample (right).}\label{fig:expB_mean_sample}
\end{figure}

The exterior and interior domains and $s(x)$ for our first 2D test are similar to those in \Cref{sec:conv_fem_numerics} except that $s(x)=0.55$ on the left rectangle. The mesh consists of 4,096 cells with 2,113 DoF; here the linear systems are solved by unpreconditioned CG; in \Cref{sec:sampling_numerics_disks,sec:sampling_numerics_MA} the samples $\mathbf u=\underline A^{-1}\underline M^{1/2}\xi$, $\xi\sim\mathcal{N}(0,I)$, are computed with a dense Cholesky factorization of $\underline A$. Line profiles through the samples of the first two experiments are shown in \Cref{sec:supp_figures}. \Cref{fig:expB_mean_sample} shows the ensemble mean and a single representative sample. The single sample clearly exhibits the effect of the spatially-varying smoothness, as the right half ($s = 0.9$) is smoother than the left half ($s = 0.55$).

\subsubsection{Test on concentric disks}
\label{sec:sampling_numerics_disks}

\begin{figure}[tbp]
  \centering
  \includegraphics[width=0.7\textwidth]{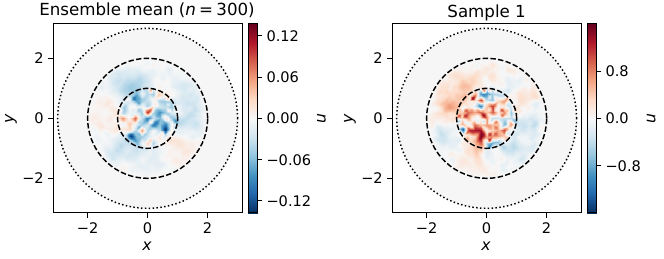}
 \caption{Concentric disks. Ensemble mean of $300$ samples (left) and the first sample (right).}\label{fig:expC_mean_sample}
\end{figure}

The interior domain is $\cD=B_{2}(0)$ inside $\cG=B_{3}(0)$ with $s(x)=0.55$ in the circle $B_{1}(0)$ and $s(x)=0.9$ in $B_{2}(0)\setminus B_{1}(0)$. This geometry tests the solver on a domain with a curved smoothness interface. The mesh has 3,072 cells with 1,569 DoF. \Cref{fig:expC_mean_sample} displays the ensemble mean and a single sample. The inner disk ($s = 0.55$) shows rougher, larger-scale spatial structure, while the outer annulus ($s = 0.9$) exhibits lower-frequency variability. In the buffer $\cG\setminus\cD$ the field vanishes.

\subsubsection{A Land--Water Application on a Multiply-Connected Domain}
\label{sec:sampling_numerics_MA}

The third experiment demonstrates the method on a realistic geographic geometry. The domain is a multiply-connected (Massachusetts) region generated by Gmsh~\citep{GeuzaineRemacle2009}, representing a coastal area where land masses are separated by water channels. The unstructured triangular mesh contains 13,884 cells and 7,071 DoF.

\begin{figure}[tbp]
  \centering
  \includegraphics[width=0.8\textwidth]{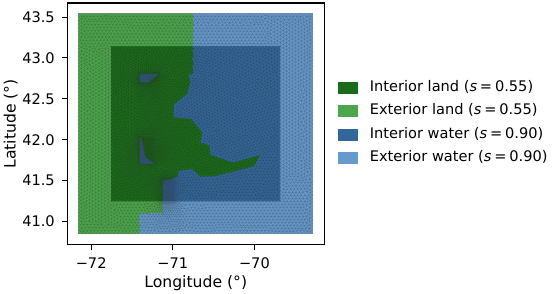}
\caption{Mesh of the multiply-connected domain (13,884 cells, 7,071 DoF) with interior and exterior land (green, $s=0.55$) and water (blue, $s=0.9$), refined near the water channels.}\label{fig:ma_mesh}
\end{figure}

The domain is partitioned into four region types (interior land, exterior land, interior water, and exterior water). The variable-order field is assigned according to surface type, with $s(x) = 0.55$ if $x \in$  land region, and 0.90 if $x \in$ water region.  The four region types are shown in \Cref{fig:ma_mesh}. The interior of the domain contains two disjoint land masses and two water channels, while a larger land region borders the exterior. This configuration is motivated by environmental statistics applications, where water bodies typically exhibit smoother spatial correlation (due to thermal mixing and diffusive transport) while land surfaces show finer-scale variability driven by topography, vegetation, and soil moisture heterogeneity.

\begin{figure}[tbp]
  \centering
  \includegraphics[width=0.85\textwidth]{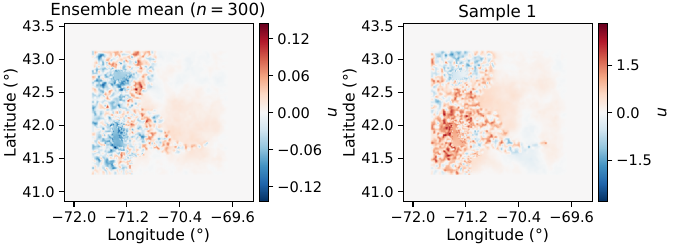}
\caption{Land--water domain. Ensemble mean of $300$ samples (left) and the first sample (right); water ($s=0.9$) is smoother than land ($s=0.55$).}\label{fig:expA_mean_sample}
\end{figure}

\Cref{fig:expA_mean_sample} shows the ensemble mean and a representative sample. The spatially-varying smoothness produces clearly distinct spatial textures in land and water regions. Water channels display broad, slowly-varying features, while land areas exhibit rapid, short-range fluctuations. This demonstrates the capability of the variable-order Whittle--Mat\'ern framework to model heterogeneous spatial fields over realistic geographies.

\begin{figure}[tbp]
  \centering
  \includegraphics[width=0.9\textwidth]{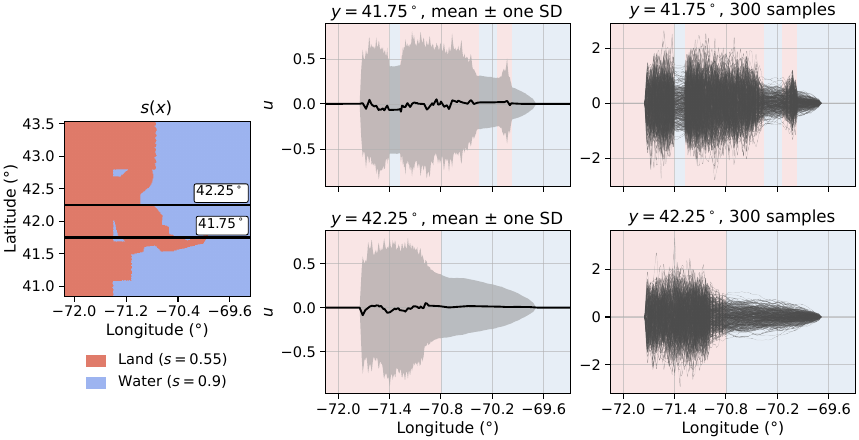}
\caption{Land--water domain. $s(x)$ with two latitude cuts (left); profiles at $y=41.75^\circ$ and $42.25^\circ$ (right), mean $\pm$ one standard deviation (shaded) and the $300$ samples.}
  \label{fig:expA_profiles}
\end{figure}

\Cref{fig:expA_profiles} displays the variable-order field $s(x)$ (left) together with one-dimensional line profiles at two latitude cuts ($y = 41.75^\circ$ and $y = 42.25^\circ$) on the right, showing the mean $\pm$ one standard deviation envelope together with all $300$ individual sample traces. The contrast in spatial correlation structure between land and water regions is clearly visible.

\subsection{Inference using ERA5 temperature data}
\label{sec:ip_numerics}\label{sec:ip_large}

\begin{figure}[tbp]
  \centering
  \includegraphics[width=0.8\textwidth]{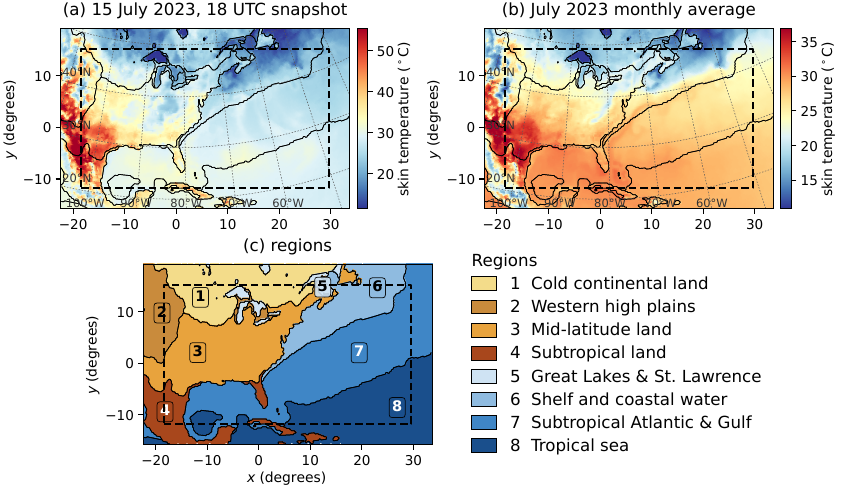}
  \caption{ERA5 skin temperature over the continental-scale domain $\cD$ (projected coordinates, in degrees of arc): (a) snapshot on 15 July 2023, 18\,UTC, (b) July 2023 monthly mean, and (c) the eight regions, numbered as in the legend; black lines are the region boundaries, and the dashed rectangle contains the observations the model uses.}
  \label{fig:era5_large}
\end{figure}

We fit the latent model to ERA5 skin temperature \citep{Hersbach2020} on a continental-scale domain where the number of observations is not relatively small compared to the number of DoF, so that the TLR route of \Cref{sec:scalable_max_like} is required. The domain $\cD$ covers the eastern and central United States, southern Canada, the Gulf of Mexico and the western North Atlantic (\Cref{fig:era5_large}). In the coordinates of a Lambert conformal conic projection, with one degree of great-circle arc ($111$\,km) as the unit of length, it is a $56\times35$ rectangle (about $6200\times3900$\,km) surrounded by a frame $\cD_t^c$ of width $4$. The mesh has $118{,}136$ triangles, of size $h\approx0.2$ ($23$\,km) in $\cD$, and $N=53{,}753$ DoF. Since $u$ vanishes outside $\cD$, its variance decays towards $\partial\cD$, and we therefore use only the points of the $0.25^\circ$ ERA5 grid at distance at least $4$ from $\partial\cD$. The observations are the July monthly means of $1979$--$2024$ at $n_o=25{,}900$ points, $41\%$ of them over land, and \Cref{tab:era5_large} lists their numbers in the eight regions.

The mean field of the observations, which ranges from $10^\circ$C to $37^\circ$C, and their linear trend are removed by a restricted likelihood. If the fields are $y^{(k)}=m+t_k\beta+e^{(k)}$, $k=1,\dots,46$, with unknown $m,\beta\in\R^{n_o}$, years $t_k$ and independent $e^{(k)}\sim\mathcal{N}(0,C(\theta))$, then $n_r=44$ orthonormal contrasts of the $y^{(k)}$ that remove constants and linear trends are independent $\mathcal{N}(0,C(\theta))$ vectors, and their likelihood~\eqref{eq:loglik} is the restricted likelihood of $\theta$. The covariance parameters change between eight regions, which we obtain from the climate record by $k$-means clustering of four features of the monthly means at each grid point (annual mean, amplitude of the annual cycle, and standard deviation and small-scale roughness of the monthly anomalies), separately over land and over water. Each region has its own $(s_r,\kappa_r,\mu_r,\sigma_{o,r})$, $32$ parameters in total. The nugget depends on the region (\Cref{sec:scalable_max_like}) because over the ocean the ERA5 skin temperature has almost no grid-scale variability, unlike over land.

\begin{table}[tbp]
\centering
\caption{{ERA5 maximum-likelihood estimates for the eight regions ($n_o=25{,}900$, $n_r=44$, $N=53{,}753$). Here $n_{o,r}$ is the number of observations in region $r$, $\widehat\nu=2\widehat s-1$, $\widehat\rho=\sqrt{8\widehat\nu}/\widehat\kappa$ is the practical range and $\widehat\sigma_o$ is the standard deviation of the nugget. A dagger marks a bound of the search.}}
\label{tab:era5_large}\label{tab:era5}
\small
\begin{tabular}{lrcccccc}
\toprule
Region & $n_{o,r}$ & $\widehat s$ & $\widehat\nu$ & $\widehat\kappa$ & $\widehat\rho$ (km) & $\widehat\mu$ & $\widehat\sigma_o$ ($^\circ$C) \\
\midrule
{Cold continental land} & 2{,}636 & {$0.797$} & {$0.59$} & {$0.005^\dagger$} & {$47{,}535$} & {$1.215$} & {$0.028$} \\
{Western high plains} & 997 & {$0.643$} & {$0.29$} & {$0.009$} & {$18{,}040$} & {$1.203$} & {$0.071$} \\
{Mid-latitude land} & 6{,}110 & {$0.779$} & {$0.56$} & {$0.019$} & {$12{,}577$} & {$1.267$} & {$0.041$} \\
{Subtropical land} & 785 & {$0.564$} & {$0.13$} & {$0.015$} & {$7{,}502$} & {$1.421$} & {$0.208$} \\
\midrule
{Great Lakes \& St.~Lawrence} & 601 & {$0.558$} & {$0.12$} & {$0.005$} & {$20{,}470$} & {$1.040$} & {$0.238$} \\
{Shelf and coastal water} & 3{,}183 & {$0.811$} & {$0.62$} & {$0.017$} & {$14{,}408$} & {$1.465$} & {$0.022$} \\
{Subtropical Atlantic \& Gulf} & 8{,}314 & {$0.988$} & {$0.98$} & {$0.334$} & {$931$} & {$1.699$} & {$0.001^\dagger$} \\
{Tropical sea} & 3{,}274 & {$0.990^\dagger$} & {$0.98$} & {$0.445$} & {$700$} & {$2.093$} & {$0.001^\dagger$} \\
\bottomrule
\end{tabular}
\end{table}

We maximize the likelihood with the nested scheme of \Cref{subsec:nest_max_like}, whose accuracy on synthetic data with known parameters is shown in \Cref{sec:synthetic}. The outer search runs over the $16$ shape parameters $(s_r,\log\kappa_r)$, with $s_r\in[0.51,0.99]$ and $\kappa_r\ge0.005$, and the inner search over the seven scale ratios and the eight relative nuggets. The search started from the estimate of a preliminary fit with a common nugget and met the stopping criterion of BOBYQA after $387$ outer evaluations. The TLR tolerance is $\epsilon=10^{-10}$ during the search and $10^{-12}$ for the final evaluation. On one $64$-core node, an outer evaluation (the tiles of $\underline A$, their TLR Cholesky factorization and \Cref{alg:qpost}) takes about $40$\,s, and an inner evaluation $6$\,s. Further details of the computation are given in \Cref{sec:supp_era5}.

{The estimates in \Cref{tab:era5_large} show that the smoothness differs between the regions. Subtropical land and the Great Lakes region are the roughest ($\widehat\nu\approx0.1$), followed by the western high plains ($\widehat\nu\approx0.3$). Cold and mid-latitude land and the shelf water are smoother ($\widehat\nu\approx0.6$), and over the open ocean the smoothness is at or next to the upper bound of the search. Over land and the shelf the practical ranges are thousands of kilometres, comparable to the size of $\cD$ or larger, so the July anomalies are coherent at the continental scale and the inverse ranges are only weakly identified. Over the open ocean the practical range is $700$ to $930$\,km. The nugget standard deviations differ by more than two orders of magnitude, from about $0.2\,^\circ$C over subtropical land and the Great Lakes to less than $0.001\,^\circ$C over the open ocean, which a common nugget cannot describe.}

\begin{figure}[tbp]
  \centering
  \includegraphics[width=0.9\textwidth]{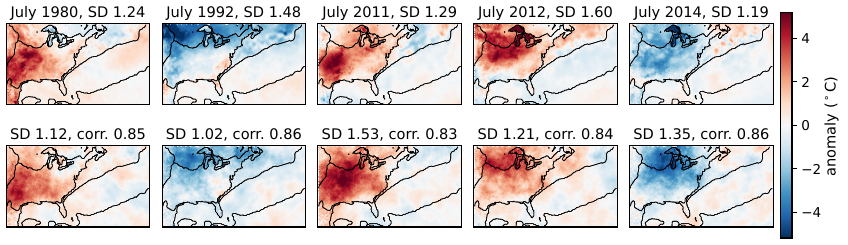}
  \caption{Detrended July skin-temperature anomalies of five years (top) and, below each, the sample of the fitted eight-region model that resembles it most (bottom), at the observation points and on the same colour scale. The five years are those with the closest samples. The titles give the spatial standard deviation in $^\circ$C and the correlation of each sample with the anomaly field above it.}
  \label{fig:era5_samples}
\end{figure}

{To check the fitted model we draw samples of $y=DH_o\mathbf u+\mathbf e$ at the estimate, with $\mathbf u$ drawn as in \Cref{sec:sampling_numerics}, and compare them with the detrended July anomalies. \Cref{fig:era5_samples} shows five of the anomaly fields and, below each, the sample of the fitted model that resembles it most. The samples have the large coherent anomalies over land and the weak, smooth anomalies over the ocean that are seen in the data. 
The pointwise standard deviation of the model, mapped in \Cref{sec:supp_era5}, increases from $0.72$ times that of the data at the edge of the observation region to $1.10$ times at its centre, an effect of the condition $u=0$ outside $\cD$.}

\section{Conclusion}\label{sec:conclusion}
In this paper, we developed the variable-order Whittle--Mat\'ern methodology in integral form for general two-dimensional domains. We proved that on suitably graded meshes the finite element covariance kernel converges at the rate $h^{\min(4\us-d/2,\,p+1)-\varepsilon}$, and that the 
cost of constructing, storing and applying the discretized operator grows only linearly with the number of DoF.  We also showed that a hierarchical low-rank computational infrastructure yields a scalable maximum likelihood method. On a continental-scale ERA5 domain with $25{,}900$ observations and $5.4\times10^4$ DoF, the method evaluates the likelihood in a few seconds once the operator is factorized, and efficiently estimates the smoothness, inverse range, scale and noise level of eight regions. In future work, we intend to explore Neumann-type boundary conditions, which reduce boundary effects on the covariance \citep{BolinSimasXiong2024} but require a different treatment of the boundary layer, relaxing the $C^\infty$ assumption on $\partial\cD$ (\Cref{rem:boundary_reg}), a theory covering discontinuous~$s$, and three-dimensional experiments with higher-order elements, for which the rate $p+1$ in~\eqref{eq:var_bound_c} becomes active.

\section*{Acknowledgments}
The corresponding author is Hamza Ruzayqat. Part of this work was done while the first author was at King Abdullah University of Science and Technology (KAUST), and the rest at the University of Colorado Boulder (CU Boulder). This work utilized the Alpine High-Performance Computing resource at CU Boulder. Alpine is jointly funded by CU Boulder, the University of Colorado Anschutz, Colorado State University, and the National Science Foundation (awards \#2201538 and \#2322260). This work utilized the Blanca condo computing resource at CU Boulder. Blanca is jointly funded by computing users and CU Boulder.

\section*{Funding}
The work of HR, DB, GT and OK was supported by KAUST baseline fund. WL is partially supported by the National Natural Science Foundation of China (Grant No. 12301496 and 12431015) and the University of Electronic Science and Technology of China (Grant No. ZYGX2024XJ041).

\section*{Data and code availability}
The ERA5 reanalysis is produced by the European Centre for Medium-Range Weather Forecasts (ECMWF). The data used in \Cref{sec:ip_numerics} were obtained from the Research Data Archive of the National Center for Atmospheric Research, where they are openly available \citep{ECMWF2019ERA5monthly,ECMWF2019ERA5}. The code that implements our methods and reproduces the experiments and figures is available at \codeurl.

\section*{Statement on AI use}
Claude (Anthropic) was used under the authors' direction for language editing, for assistance with proof verification, for generating the figures and for literature, references, and internal-consistency checking. The code was initially written by the first two authors and AI was later used to correct some bugs and improve performance.  The authors checked all AI-assisted material and take full responsibility for the content of this paper.

\appendix
\crefalias{section}{appendix}

\section{Technical ingredients for the proof of \Cref{thm:cov_bound_variable}}\label{app:ingredients}

This appendix collects the statements of the auxiliary results invoked in the proof of \Cref{thm:cov_bound_variable}, which are the Rayleigh--Ritz eigenvalue comparison, the elliptic regularity estimates, the embeddings of the $\dot{H}_A^\sigma$ scale into standard Sobolev spaces, and the resolvent and fractional-power approximation estimates. With the exception of the short proofs of \Cref{lem:RR} and \Cref{prop:norm_equiv_variable}, their proofs are given in \Cref{sec:supp_proofs}.

\begin{lemma}\label{lem:RR}
For all $j=1,\ldots,n_h$ and all $\tau>0${, we have} $\lambda_{j,h}\ge\lambda_j$ and hence $\lambda_{j,h}^{-\tau}\le\lambda_j^{-\tau}$.
\end{lemma}

\begin{proof}
This follows immediately from the min–max (Courant–Fischer) characterization of eigenvalues,
since $V_h \subset \dot{H}_A^1$ is a subspace.
\end{proof}

The boundary behavior of the solution $u=A^{-1}f$ is governed by the local order $s(x)$ near~$\partial\cD$ where one has $u(x)\sim \dist(x,\partial\cD)^{s(x)}$ as $\dist(x,\partial\cD)\to 0$ \citep{RosOtonSerra2014,Grubb2015}. 
Freezing the order at $s_0:=s(x_0)$ for $x_0\in\overline\cD$ yields the integral-form operator $A_{s_0}=(\kappa^2-\Delta)^{s_0}$ (restricted, not spectral, fractional power), a classical pseudodifferential operator of order $2s_0$ satisfying the $\mu$-transmission condition with $\mu=s_0$ \citep[Lemma~2.9, Example~2.8]{Grubb2015}. For $f\in L_2(\cD)$, \citet[Thms.~5.4,~7.1]{Grubb2015} give the decomposition
\begin{equation}\label{eq:grubb_pointwise}
u(x) \;=\; \dist(x,\partial\cD)^{s_0}\,v_0(x)\;+\;w(x),\qquad x\in\cD,
\end{equation}
with $v_0\in H^{s_0-\varepsilon}(\cD)$ and $w\in H^{2s_0-\varepsilon}(\cD)$. Since $\dist(\cdot,\partial\cD)^{s_0}\in H^\sigma$ exactly for $\sigma<s_0+\tfrac12$, this yields the sharp global estimate
\begin{equation}\label{eq:grubb_global}
\|u\|_{H^{\min(2s_0,\,s_0+1/2)-\varepsilon}(\cD)} \;\le\; C_\varepsilon\,\|f\|_{L_2(\cD)},
\end{equation}
the half-order cap being caused by the boundary singularity.
For the variable-order operator $A$, the localization-and-freezing argument of \citet[Appendix~A]{RuzayqatLeiBolin2026} applies~\eqref{eq:grubb_global} pointwise with $s_0=s(x_0)$, absorbing the order variation into an error controlled by the modulus of continuity of $s$; the resulting regularity is the following.

\begin{proposition}[{\citealp[Proposition~4.2]{RuzayqatLeiBolin2026}}]\label{prop:reg_variable}
Let $s:\overline{\cG}\to[\us,\os]\subset(0,1)$ with $s\in C(\overline{\cG})$ satisfying the log-H\"older condition $|s(x)-s(y)|\log\bigl(e+1/|x-y|\bigr)\le C_{\log}$ for all $x,y\in\overline{\cG}$ and some constant $C_{\log}<\infty$, and let $\cG$ be a bounded Lipschitz domain.
For every $\varepsilon>0$, the following hold for $u=A^{-1}f$ with $f\in L_2(\cG)$.
\begin{enumerate}[label=(\roman*)]
\item Interior regularity (used in \Cref{sec:supp_proofs} to control the interior piece $\chi_0u$ of the decomposition~\eqref{eq:var_decomposition_c}):
Assume $\us>d/4$. For every $\cD'\Subset\cD$, let $\underline{s}':=\min_{\overline{\cD'}}s$; there exists $C_{\varepsilon,\cD'}>0$, depending on $\dist(\cD',\partial\cD)>0$, such that
\begin{equation}\label{eq:var_reg_interior}
\|u\|_{H^{2\underline{s}'-\varepsilon}(\cD')} \le C_{\varepsilon,\cD'}\,\|f\|_{L_2(\cG)}.
\end{equation}
\item Global regularity:
If, in addition, $\cD$ and $\cG$ are $C^\infty$ domains, then there exists $C_\varepsilon>0$ such that
\begin{equation}\label{eq:var_reg_global}
\|u\|_{H^{\min(2\us,\;\us+1/2)-\varepsilon}(\cG)} \le C_\varepsilon\,\|f\|_{L_2(\cG)}.
\end{equation}
\end{enumerate}
\end{proposition}

The proof of \Cref{prop:reg_variable}, given in \citet[Appendix~A]{RuzayqatLeiBolin2026}, proceeds by freezing the variable order at a point $x_0$, comparing the variable-order operator with the constant-order operator $\tilde{A}_{s_0}=(\kappa^2-\Delta)^{s_0}$ (and its weak bilinear form) where $s_0=s(x_0)$, and applying the known regularity theory for constant-order fractional operators; the local boundedness step relies on a result quoted from \citet{Cozzi2017}. Throughout, $\omega(\rho):=\sup\{|s(x)-s(y)|:x,y\in\overline{\cG},\,|x-y|\le\rho\}$ denotes the modulus of continuity of~$s$ and $B_\rho(x)$ a ball of radius $\rho$ centred at $x$.

\begin{remark}\label{rem:reg_lift}
We will also use \Cref{prop:reg_variable} in the following lifted form. For data $f\in H^\vartheta(\cG)$ with $\vartheta\in[0,2\us]$, the same localization-and-freezing argument, run with the frozen-order transmission estimates of \citet[Thms.~5.4,~7.1]{Grubb2015} and \citet[Thms.~4.6,~6.9--6.10]{AbelsGrubb2023} at the data level $H^\vartheta$, yields the global shift $
\|u\|_{H^{\min(2\us+\vartheta,\;\us+1/2)-\varepsilon}(\cG)}\;\le\; C_\varepsilon\,\|f\|_{H^\vartheta(\cG)}$, together with the corresponding interior shifts of order $2\underline{s}'+\vartheta$ on subdomains $\cD'\Subset\cD$, where $\underline{s}'=\min_{\overline{\cD'}}s$ as in~(i). These lifted bounds are used in the proofs of \Cref{prop:spectral_basic} and of the graded-mesh estimates.
\end{remark}

\begin{remark}\label{rem:boundary_reg}
The $C^\infty$ assumption on $\partial\cD$ is used only in the boundary charts when proving the global regularity, via \citet[Theorem~7.1]{Grubb2015}, whose $\mu$-transmission pseudodifferential calculus requires smooth coordinate diffeomorphisms.
The proof for interior regularity requires no regularity of~$\partial\cD$.
The threshold $\us+\tfrac{1}{2}$ is intrinsic{, as} it reflects $\dist(x,\partial\cD)^{s_0}\in H^\sigma(0,1)$ 
iff $\sigma<s_0+\tfrac{1}{2}$, a property that holds whenever $\dist(\cdot,\partial\cD)$ is $C^{1,1}$ near $\partial\cD$, i.e.\ whenever $\partial\cD\in C^{1,1}$.
A $C^{1,1}$ H\"older-space analogue exists \citep[Theorem~1.2]{RosOtonSerra2014}, but it requires $f\in L_\infty$ (rather than $f\in L_2$) and yields only $u/\delta^s\in C^\alpha$ for small $\alpha<\min(s,1{-}s)$, which is too weak for the Sobolev estimate~\eqref{eq:var_reg_global}.
A Sobolev-space boundary regularity result for $C^{1,1}$ or $C^{k,\alpha}$ domains matching Grubb's $H^{s_0+1/2-\varepsilon}$ bound would allow the $C^\infty$ hypothesis to be relaxed.
\end{remark}

The following results provide the $h$-dependent convergence rates
required in the main theorem.
They are structured as (i)~a single-application rate via the
Balakrishnan integral (\Cref{prop:spectral_basic}), which is $\tau$-independent; and (ii)~a general-$\tau$ operator
norm bound (\Cref{cor:general_tau}). An intermediate iterative rate for
integer powers, used to derive the latter, is stated and proved in \Cref{sec:supp_proofs}.

The operator-adapted spaces $\dot{H}_A^\sigma$ are defined spectrally and do not, a priori, coincide with standard Sobolev spaces.
The following embedding translates $\dot{H}_A^\sigma$ regularity into classical $H^r(\cG)$ regularity; it is used in the resolvent duality argument (\Cref{sec:supp_proofs}) and in controlling the intermediate factors that appear when the covariance operator $A^{-2}$ is split into fractional powers.

\begin{proposition}
\label{prop:norm_equiv_variable}
Under the form comparison~\eqref{eq:form_comparison} and the variable-order regularity (\Cref{prop:reg_variable}), for every $\varepsilon>0$ and $\sigma\in[0,2]$, $
\dot{H}_A^\sigma(\cG) \hookrightarrow H^{\sigma r_g/2 - \varepsilon}(\cG)$,
where $r_g :=\min(2\us,\us+1/2)$.
For $\sigma\in[0,1]$, $\dot{H}_A^\sigma \hookrightarrow H^{\sigma\us}(\cG)$ (no $\varepsilon$-loss).
\end{proposition}

\begin{proof}
At $\sigma=0$, $\dot H_A^0=L_2(\cG)$. At $\sigma=1$, the left inequality in~\eqref{eq:form_comparison} gives $\dot H_A^1\hookrightarrow H^{\us}(\cG)$. At $\sigma=2$, $v=A^{-1}(Av)$ and \Cref{prop:reg_variable}(ii) give $\dot H_A^2\hookrightarrow H^{r_g-\varepsilon}(\cG)$. Complex interpolation \citep[Theorem~4.2.1]{BerghLofstrom1976} between $\sigma=0$ and $\sigma=1$ yields $\dot H_A^\sigma\hookrightarrow H^{\sigma\us}(\cG)$ for $\sigma\in[0,1]$ without loss, and between $\sigma=0$ and $\sigma=2$ yields $\dot H_A^\sigma\hookrightarrow H^{\sigma r_g/2-\varepsilon}(\cG)$ for $\sigma\in(1,2]$, after absorbing $\sigma\varepsilon/2$ into~$\varepsilon$.
\end{proof}

Integrating the resolvent error estimate (stated and proved in \Cref{sec:supp_proofs}) against the Balakrishnan kernel $t^{-\tau}$ yields an operator-norm bound for $A^{-\tau}-A_h^{-\tau}\Pi_h$ whose rate is, crucially, independent of~$\tau$ (the constant is uniform for $\tau$ bounded away from zero, which covers all our applications).
This $\tau$-independence of the rate is what allows us to split $A^{-2}$ (as we will see later on) at an arbitrary fractional exponent without losing convergence order. The proofs also use the lifted elliptic regularity recorded in \Cref{rem:reg_lift}.

\begin{proposition}
\label{prop:spectral_basic}
For $\tau\in(0,1)$, $\vartheta\in[0,2\us]$, and every $\varepsilon>0$,
\begin{equation}\label{eq:spectral_basic}
\|A^{-\tau}-A_h^{-\tau}\Pi_h\|_{\LL(H^\vartheta(\cG),L_2(\cG))}
\;\le\; C\,h^{\min(\tilde{r}(\us,\vartheta)-\varepsilon,\;p+1)},
\end{equation}
where $\tilde{r}(\us,\vartheta) := \min(2\us+\vartheta,\;\us+\tfrac{1}{2}) + \min(2\us,\;\us+\tfrac{1}{2}) - 2\us$.
\end{proposition}

Note that the rate is independent of $\tau$, while the constant is uniform for $\tau\in[\tau_0,1)$ for each fixed $\tau_0>0$ (with $\varepsilon$ small relative to $\tau_0$); every application below has $\tau\ge d/(4\us)\ge1/4$. When $\us\le 1/2$, we have $h^{\min(2\us+\vartheta,\,\us+1/2)-\varepsilon}$ (capped at $p+1$).
In particular, for $\vartheta=0$, the rate is $h^{2\us-\varepsilon}$ (the ceiling does not bind since $2\us\le\us+1/2$).  When $\us>1/2$, the rate is $h^{\min(1-\varepsilon,\,p+1)}$ for every $\vartheta\in[0,2\us]$.

\begin{corollary}
\label{cor:general_tau}
For every $\tau \in (0,2]$, $\vartheta\in[0,2\us]$, and $\varepsilon>0$,
\begin{equation}\label{eq:general_tau}
\|A^{-\tau}-A_h^{-\tau}\Pi_h\|_{\LL(H^\vartheta(\cG),L_2(\cG))}
\;\le\; C\,h^{\min(\rho_\tau(\us,\vartheta)-\varepsilon,\;p+1)},
\end{equation}
where $\rho_\tau(\us,\vartheta) :=
\min\bigl(\max(2\tau,2)\us+\vartheta,\;4\us+\vartheta,\;\us+\tfrac{1}{2}\bigr)$  if $\us\le 1/2$, and 1 when $\us>1/2$. In particular, for $\vartheta=0$ and $\us\le 1/2$, we have for $\tau\in(0,1]$, the rate is $h^{2\us-\varepsilon}$ (from \Cref{prop:spectral_basic}; $\tau$-independent; the ceiling $\us+1/2\ge 2\us$ does not bind), and for $\tau\in(1,2]$, the rate is $h^{\min(2\tau\us,\,\us+1/2)-\varepsilon}$ (increases with $\tau$, capped by $\us+1/2$). When $\us>1/2$ the rate is $h^{1-\varepsilon}$ for all $\tau>0$ and all $\vartheta\in[0,2\us]$.
\end{corollary}

\section{Auxiliary results and proofs}\label{sec:supp_proofs}

The elliptic regularity estimate \Cref{prop:reg_variable} is quoted from the companion paper; its proof is given in \citet[Appendix~A]{RuzayqatLeiBolin2026}, and \Cref{prop:norm_equiv_variable} is proved in \Cref{app:ingredients}.

The C\'ea and Aubin--Nitsche steps below require energy-norm interpolation estimates. Since the form comparison~\textup{(\ref{eq:form_comparison})} bounds the energy norm from \emph{above} only by the $H^{\os}$-norm, a global pairing of the energy norm with $H^{\us}$-interpolation estimates is not available. Instead we use the following localized estimate, which exploits the fact that on a small patch the order varies by at most the modulus of continuity $\omega(\rho):=\sup\{|s(x)-s(y)|:x,y\in\overline{\cG},\,|x-y|\le\rho\}$, kept under control by the log-H\"older condition.

\begin{lemma}[Localized energy-norm interpolation]\label{lem:local_energy_interp}
Let $I_h$ be the Scott--Zhang interpolant onto $\Vh$, let $\vartheta\in[0,2\us]$, and let $u=A^{-1}f$ with $f\in H^\vartheta(\cG)$. Then for every $\varepsilon'>0$,
\begin{equation}\label{eq:local_energy_interp}
\|u-I_hu\|_{\Vks}\;\le\; C\,h^{\min(r^*(\us,\vartheta),\,p+1)-\us-\varepsilon'}\,\|f\|_{H^\vartheta(\cG)},
\qquad r^*(\us,\vartheta):=\min(2\us+\vartheta,\;\us+\tfrac12),
\end{equation}
and likewise $\|u-I_hu\|_{L_2(\cG)}\le C\,h^{\min(r^*(\us,\vartheta),\,p+1)-\varepsilon'}\|f\|_{H^\vartheta(\cG)}$.
\end{lemma}

\begin{proof}
Fix $\rho>0$, cover $\overline{\cG}$ by finitely many balls $B_j:=B_\rho(x_j)$ with enlargements $B_j^*:=B_{2\rho}(x_j)$, and set $s_j^-:=\min_{\overline{B_j^*}}s$, $s_j^+:=\max_{\overline{B_j^*}}s$, so that $s_j^+-s_j^-\le\omega(4\rho)$. Write $e:=u-I_hu$ and split the double integral defining $|e|_\Vks^2$ into near-diagonal contributions with $x\in B_j$, $|x-y|<\rho$, and far contributions with $|x-y|\ge\rho$. For the far contributions the kernel $\gamma$ is bounded, so they are controlled by $\|e\|_{L_2(\cG)}^2$. On the near-diagonal contributions $\beta(x,y)\le s_j^+$, whence, as in the proof of the form comparison \citep[Proposition~3.3]{RuzayqatLeiBolin2026}, they are bounded by $C|e|_{H^{s_j^+}(B_j^*)}^2$. The local regularity of $u$ on $B_j^*$ is furnished by the localization-and-freezing argument of \citet[Appendix~A]{RuzayqatLeiBolin2026} together with the frozen-order estimates of \citet{Grubb2015}{. On} interior patches $u\in H^{\min(2s_j^-+\vartheta,\,p+1)-\varepsilon''}(B_j^*)$, while on patches meeting $\partial\cD$ the boundary profile caps the local regularity at $s_j^-+\tfrac12-\varepsilon''$, in both cases with norm bounded by $C\|f\|_{H^\vartheta(\cG)}$. Since the Scott--Zhang interpolant is local and stable,
\[
\|e\|_{H^{s_j^+}(B_j^*)}\le C\,h^{\min(r_j,\,p+1)-s_j^+}\|f\|_{H^\vartheta(\cG)},
\qquad r_j:=\min\bigl(2s_j^-+\vartheta,\;s_j^-+\tfrac12\bigr)-\varepsilon'',
\]
and $r_j-s_j^+\ge r^*(\us,\vartheta)-\us-2\omega(4\rho)-\varepsilon''$ because $s_j^-\ge\us$. Choosing $\rho$ so small that $2\omega(4\rho)\le\varepsilon'/2$ and summing the finitely many patch contributions yields~\eqref{eq:local_energy_interp}; the $L_2(\cG)$ bound is the global Scott--Zhang estimate at the regularity $r^*(\us,\vartheta)$ of \Cref{rem:reg_lift}.
\end{proof}

The Balakrishnan representation expresses each fractional power $A^{-\tau}$ as a weighted integral of resolvents $(tI+A)^{-1}$.
The following lemma quantifies the $L_2$ error when the continuous resolvent is replaced by its FE counterpart; it is the pointwise-in-$t$ input to every subsequent operator-approximation estimate.

\begin{lemma}
\label{lem:resolvent_variable}
Let $t\ge 0$, $\varepsilon'>0$, and $g\in H^\vartheta(\cG)$ with $\vartheta\in[0,2\us]$. Then:
\begin{equation}\label{eq:resolvent_error_variable}
\|(tI+A)^{-1}g - (tI+A_h)^{-1}\Pi_h g\|_{L_2(\cG)}
\;\le\; C\,h^{\min(\tilde{r}(\us,\vartheta)-\varepsilon',\,p+1)}\,(t+\lambda_1)^{-1+\varepsilon'}\,\|g\|_{H^\vartheta(\cG)},
\end{equation}
where $\tilde{r}(\us,\vartheta) := r^*(\us,\vartheta) + r_g - 2\us$, with $r_g=\min(2\us,\us+1/2)$ and $r^*(\us,\vartheta)$ as in \Cref{lem:local_energy_interp}. In addition, the elementary stability bound $\|(tI+A)^{-1}g - (tI+A_h)^{-1}\Pi_h g\|_{L_2(\cG)}\le2(t+\lambda_1)^{-1}\|g\|_{L_2(\cG)}$ holds.
\end{lemma}

The boundary singularity $u\sim \dist(x,\partial\cD)^{s_0}$ caps $r^*$ at $\us+\tfrac{1}{2}$ regardless of data smoothness $\vartheta$; explicitly, $\tilde r(\us,\vartheta)=\min(2\us+\vartheta,\,\us+1/2)$ when $\us\le1/2$, and $\tilde r\equiv1$ when $\us>1/2$.

\begin{proof}[Proof of \Cref{lem:resolvent_variable}]
The stability bound follows from $\|(tI+A)^{-1}\|_{\LL(L_2(\cG))}\le(t+\lambda_1)^{-1}$ together with its discrete counterpart, since $\lambda_{1,h}\ge\lambda_1$ by \Cref{lem:RR}. For the rate bound, let $u^t:=(tI+A)^{-1}g$ and $u_h^t:=(tI+A_h)^{-1}\Pi_hg$. The shifted form $\cA_t(u,v):=t\langle u,v\rangle_{L_2(\cG)}+\cA^{s(\cdot)}(u,v)$ is an inner product on $\Vks$ with norm $\|w\|_{\cA_t}^2=t\|w\|_{L_2(\cG)}^2+\|w\|_\Vks^2$, and the Galerkin error is quasi-optimal in it{, that is,} $\|u^t-u_h^t\|_{\cA_t}=\inf_{v_h\in\Vh}\|u^t-v_h\|_{\cA_t}$. Writing $u^t=A^{-1}f_t$ with $f_t:=A(tI+A)^{-1}g$ and noting the spectral bound $\lambda/(t+\lambda)\le1$, we get $\|f_t\|_{L_2(\cG)}\le\|g\|_{L_2(\cG)}$ uniformly in $t$, so \Cref{lem:local_energy_interp} applies to $u^t$ uniformly in $t$ and yields, together with the analogous estimate for the adjoint solution $z^t:=(tI+A)^{-1}\psi$ in the Aubin--Nitsche duality step, the fixed-rate bound
\begin{equation}\label{eq:resolvent_fixed_rate}
\|u^t-u_h^t\|_{L_2(\cG)}\;\le\; C\,(1+t)\,h^{\min(\tilde r(\us,0)-\varepsilon',\,p+1)}\,\|g\|_{L_2(\cG)},
\end{equation}
where the factor $(1+t)$ collects the terms $\sqrt t\,h^{r_g}$ contributed by the $t\|\cdot\|_{L_2}^2$-part of the $\cA_t$-norm; estimate~\eqref{eq:resolvent_fixed_rate} serves only as the $t$-uniform anchor of the argument, the decay in $t$ coming from the interpolation families below. At $t=0$, using the datum $f_0=g\in H^\vartheta(\cG)$ and the lifted regularity of \Cref{rem:reg_lift}, the same argument gives the data-boosted rate $\|u^0-u_h^0\|_{L_2(\cG)}\le C h^{\min(\tilde r(\us,\vartheta)-\varepsilon',\,p+1)}\|g\|_{H^\vartheta(\cG)}$, which is the case $t=0$ of~\eqref{eq:resolvent_error_variable}. The decaying estimate~\eqref{eq:resolvent_error_variable} for $t>0$ follows by interpolating between the primal and dual endpoint regularities with $t$-dependent weights, exactly as in the two-parameter resolvent analyses of \citet[Section~4]{BonitoPasciak2015} and \citet{BolinKirchnerKovacs2020}{. The} dual solution satisfies $\|z^t\|_{L_2(\cG)}\le(t+\lambda_1)^{-1}\|\psi\|_{L_2(\cG)}$ and $\|z^t\|_{H^{r_g-\varepsilon''}(\cG)}\le C\|\psi\|_{L_2(\cG)}$, so its interpolation error obeys the family $\|z^t-I_hz^t\|_{L_2(\cG)}\le C h^{\varpi r_g}(t+\lambda_1)^{\varpi-1}\|\psi\|_{L_2(\cG)}$, $\varpi\in[0,1]$, with the analogous energy-norm family through \Cref{lem:local_energy_interp}, and the corresponding families hold for $u^t$. Optimizing $\varpi$ regime-by-regime in $t$, the argument of the cited works {(}which uses only self-adjointness, $\lambda_1>0$, \Cref{lem:RR}, and the $t$-uniform interpolation estimates above, and therefore carries over to the variable-order pair $(A,A_h)$ with only notational changes{)} yields~\eqref{eq:resolvent_error_variable}, the $\varepsilon'$ in the exponent of $(t+\lambda_1)$ absorbing the endpoint losses.
\end{proof}

\begin{proof}[Proof of \Cref{prop:spectral_basic}]
By the Balakrishnan representation~\textup{(\ref{eq:Balakrishnan})}, for any $g\in H^\vartheta(\cG)$:
\begin{equation}\label{eq:bala_diff}
A^{-\tau}g - A_h^{-\tau}\Pi_h g
= \frac{\sin(\pi\tau)}{\pi}\int_0^\infty t^{-\tau}\bigl[(tI+A)^{-1}g - (tI+A_h)^{-1}\Pi_h g\bigr]\,dt.
\end{equation}
Applying the resolvent error estimate (\Cref{lem:resolvent_variable}) pointwise in~$t$, we have
\[
\bigl\|\bigl[(tI+A)^{-1}-(tI+A_h)^{-1}\Pi_h\bigr]g\bigr\|_{L_2(\cG)}
\;\le\; C\,h^{\min(\tilde{r}(\us,\vartheta)-\varepsilon/2,\,p+1)}\,(t+\lambda_1)^{-1+\varepsilon/2}\,\|g\|_{H^\vartheta(\cG)}.
\]
Taking norms and integrating, we get
\begin{align*}
\|A^{-\tau}g-A_h^{-\tau}\Pi_h g\|_{L_2(\cG)}
&\le C\,h^{\min(\tilde{r}-\varepsilon/2,\,p+1)}\,\|g\|_{H^\vartheta}\cdot\frac{\sin(\pi\tau)}{\pi}\int_0^\infty t^{-\tau}(t+\lambda_1)^{-1+\varepsilon/2}\,dt.
\end{align*}
Multiplied by the prefactor $\sin(\pi\tau)/\pi$, which vanishes linearly as $\tau\to1^-$ and cancels the $(1-\tau)^{-1}$ blow-up of the integral, the last display is finite for every $\tau\in(\varepsilon/2,1)$ and bounded uniformly for $\tau\in[\tau_0,1)$ with any fixed $\tau_0>\varepsilon/2$; since every application has $\tau\ge d/(4\us)\ge1/4$, we may take $\varepsilon<1/2$.
\end{proof}

For the covariance operator $A^{-2}$ we need the error of the \emph{second} power, not just the first.
The next result obtains the $n=2$ rate by a telescoping identity combined with a duality bootstrap that exploits the self-adjointness of the error operator $A^{-1}-A_h^{-1}\Pi_h$.

\begin{proposition}
\label{prop:iterate}
For $n\in\{1,2\}$, $\vartheta\in[0,2\us]$, and every $\varepsilon>0$:
\begin{equation}\label{eq:iterate}
\|A^{-n}g-A_h^{-n}\Pi_h g\|_{L_2(\cG)}
\;\le\; C\,h^{\min(\rho_n(\us,\vartheta)-\varepsilon,\;p+1)}\,\|g\|_{H^\vartheta(\cG)},
\end{equation}
where $\rho_n(\us,\vartheta) := \min(2n\us+\vartheta,\;\us+\tfrac{1}{2})$ if $\us\le 1/2$, and 1 if $\us>1/2$. When $\us\le 1/2${, we have} $\rho_1(\us,0)=2\us$ and $\rho_2(\us,0)=\min(4\us,\,\us+1/2)$.
\end{proposition}

\begin{proof}[Proof of \Cref{prop:iterate}]
\textbf{Regime $\us\le 1/2$}: here $r_g=2\us$. For $n=1$, take $t=0$ in \Cref{lem:resolvent_variable}, giving the rate $\rho_1(\us,\vartheta)=\min(2\us+\vartheta,\,\us+1/2)$. For $n=2$ with $\vartheta=0$, write
\begin{equation}\label{eq:iter_split}
A^{-2}g-A_h^{-2}\Pi_h g
= \underbrace{A^{-1}\bigl(A^{-1}g-A_h^{-1}\Pi_h g\bigr)}_{\mathrm{(I)}}
+ \underbrace{(A^{-1}-A_h^{-1}\Pi_h)\,A_h^{-1}\Pi_h g}_{\mathrm{(II)}}.
\end{equation}
For (II), set $w:=A_h^{-1}\Pi_hg$ and $u:=A^{-1}g\in H^{2\us-\varepsilon'}(\cG)$. We claim $\|w\|_{H^{2\us-\varepsilon'}(\cG)}\le C\|g\|_{L_2(\cG)}${. To see this,} split $w=I_hu+(w-I_hu)$, bound the first piece by the $H^t$-stability of the Scott--Zhang interpolant \citep[Theorem~4.1]{ScottZhang1990}, and the second, a finite element function, by the inverse inequality $\|w-I_hu\|_{H^{2\us-\varepsilon'}}\le Ch^{-\us+\varepsilon'}\|w-I_hu\|_\Vks$ combined with C\'ea's lemma and the localized interpolation estimate $\|u-I_hu\|_\Vks\le Ch^{\us-\varepsilon'/2}\|g\|_{L_2(\cG)}$ (\Cref{lem:local_energy_interp} with $\vartheta=0$); the powers of $h$ cancel up to $h^{\varepsilon'/2}$. Applying \Cref{lem:resolvent_variable} with data $w$ (i.e., $\vartheta'=2\us-\varepsilon'$) gives $\|\mathrm{(II)}\|_{L_2(\cG)}\le C\,h^{\min(4\us,\,\us+1/2)-\varepsilon}\|g\|_{L_2(\cG)}$.

For (I), let $E_1:=A^{-1}-A_h^{-1}\Pi_h$, which is self-adjoint on $L_2(\cG)$. Since $A^{-1}:H^{-2\us+\varepsilon'}(\cG)\to L_2(\cG)$ is bounded by duality and \Cref{prop:reg_variable}(ii), it suffices to bound $\|E_1g\|_{H^{-2\us+\varepsilon'}(\cG)}$. Duality, self-adjointness of $E_1$, and \Cref{lem:resolvent_variable} applied to $E_1\phi$ with $\phi\in H^{2\us-\varepsilon'}(\cG)$ give $\|E_1g\|_{H^{-2\us+\varepsilon'}(\cG)}\le C\,h^{\min(4\us,\,\us+1/2)-\varepsilon}\|g\|_{L_2(\cG)}$, hence the same bound for (I). Combining confirms $\rho_2(\us,0)=\min(4\us,\,\us+1/2)$.

\textbf{Regime $\us>1/2$}: now $r_g=\us+1/2<2\us$ and \Cref{lem:resolvent_variable} gives the ceiling-limited rate $h^{\min(1-\varepsilon',\,p+1)}$ for every $\vartheta\in[0,2\us]$, which settles $n=1$. For $n=2$, in the telescoping~\eqref{eq:iter_split} the discrete solution $w$ has regularity at most $H^{\us+1/2-\varepsilon'}(\cG)$ and $\tilde r(\us,\us+1/2-\varepsilon')=1$, so $\|\mathrm{(II)}\|\le Ch^{1-\varepsilon}\|g\|_{L_2}$; the duality argument for (I) runs with $\phi\in H^{\us+1/2-\varepsilon'}(\cG)$ and $A^{-1}:H^{-r_g+\varepsilon'}\to L_2$ bounded, giving the same rate. The boundary ceiling caps both the primal and adjoint regularity, so $\rho_n(\us,\vartheta)=1$ for $n\in\{1,2\}$.
\end{proof}

We next prove the graded-mesh estimates \textup{(\ref{eq:graded_resolvent})} and \textup{(\ref{eq:graded_frac})} used in the proof of the main theorem. Throughout, $\cT_h$ is $\varsigma$-graded toward $\partial\cD$ with $\varsigma\ge\varsigma^\star(\us)$, $\alpha=\min(4\us-d/2,\,p+1)$, and $s_\partial:=\min_{x\in\partial\cD}s(x)\ge\us$.

\begin{proof}[Proof of the graded resolvent estimate~\textup{(\ref{eq:graded_resolvent})}]
Fix $\vartheta\in[0,2\us]$, $f\in H^\vartheta(\cG)$, and let $u=A^{-1}f$ with the decomposition~\textup{(\ref{eq:var_decomposition_c})}.

\emph{Step 1: primal energy estimate.} For the regular pieces, $\chi_0u,w_k\in H^{\min(2\us+\vartheta,\,p+1)-\varepsilon'}(\cD)$ with norm $\le C\|f\|_{H^\vartheta}$, by the interior regularity of \Cref{prop:reg_variable}(i) lifted to $H^\vartheta$ data as in \Cref{rem:reg_lift} for $\chi_0u$, and by the transmission regularity of \citet[Thms.~6.9--6.10]{AbelsGrubb2023} for $w_k$. Throughout this proof (Steps~1 and~2) the energy norm is localized patchwise exactly as in the proof of \Cref{lem:local_energy_interp}; since the worst-case local order in the layer estimates below is $s_k$ itself, and at least $\us$ elsewhere, the local and global indices agree up to $\omega$-losses absorbed into $\varepsilon'$, and we state the resulting bounds in the $H^{\us}$-scale for readability. Since $h_T\le Ch$ on the graded mesh, the Scott--Zhang interpolant gives
\[
\|\chi_0u-I_h(\chi_0u)\|_{H^{\us}(\cD)}+\sum_k\|w_k\chi_k-I_h(w_k\chi_k)\|_{H^{\us}(\cD)}
\le C_{\varepsilon'}\,h^{\min(2\us+\vartheta,\,p+1)-\us-\varepsilon'}\|f\|_{H^\vartheta(\cG)}.
\]
For the singular layers, write $L_k:=\dist(\cdot,\partial\cD)^{s_k}v_k\chi_k$ and split the elements into the boundary strip $S_h:=\{T:\dist(T,\partial\cD)\le c\,h^\varsigma\}$ and the bulk. In the bulk, an element at distance $r$ has $h_T\asymp h\,r^{1-1/\varsigma}$ and, by the expansion of $v_k$ to order $p$ furnished by \citet[Thm.~4.6]{AbelsGrubb2023} (the expansion remainder has the regularity of the $w_k$ and is absorbed into the regular pieces at an $\varepsilon'$-loss), $|L_k|_{H^{p+1}(T)}\le C\,r^{s_k-(p+1)}\|f\|_{H^\vartheta}$ elementwise; here the coefficient regularity needed for the expansion is available because $\alpha\le s_\partial+2\us+\tfrac12$, which follows from $\alpha\le4\us-d/2$ and $2\us-s_\partial\le\us<\tfrac{d+1}2$. We record explicitly the data-regularity hypothesis under which these expansions are invoked{. The} data satisfy $f\in H^\vartheta(\cG)$ with $\vartheta\in[0,2\us]$, the only range used here and in~\textup{(\ref{eq:graded_frac})} ($\vartheta=0$ for Term~I and $\vartheta=\zeta r_g/2-\varepsilon'\le2\us$ for Term~II of the proof of the main theorem), and for this range \citet[Thms.~4.6,~6.9--6.10]{AbelsGrubb2023} provide the expansion to the finite order permitted by the data, with coefficient bounds in the weighted (Kufner-scale) norms; both the elementwise bulk bound above and the strip bound below are consequences of this weighted regularity, and no pointwise ($L_\infty$) control of $v_k$ is used. Hence
\[
\begin{aligned}
\sum_{T\notin S_h}h_T^{2(p+1-\us)}|L_k|_{H^{p+1}(T)}^2
&\le C\,h^{2(p+1-\us)}\!\int_{c\,h^\varsigma}^{1}\! r^{2[(1-1/\varsigma)(p+1-\us)+s_k-(p+1)]}\,dr\\
&\le C\,h^{2\min(\varsigma(s_k+\frac12-\us),\,p+1-\us)-\varepsilon'},
\end{aligned}
\]
by evaluating the integral at its lower limit when it diverges. On the strip, elements have size $h^\varsigma$ and the direct bound $\|L_k\|_{H^{\us}(S_h)}\le C\,(h^\varsigma)^{s_k+\frac12-\us-\varepsilon'}\|f\|_{H^\vartheta}$ follows from the one-dimensional normal-direction scaling of $\dist(\cdot,\partial\cD)^{s_k}$ in the weighted norms just described, together with the $H^{\us}$-stability of $I_h$. Both contributions are $O\bigl(h^{\min(\varsigma(s_k+1/2-\us),\,p+1-\us)-\varepsilon'}\bigr)$, and since $s_k\ge\us$ and $\varsigma\ge2(\alpha-\us)$, this is $O(h^{\alpha-\us-\varepsilon'})$. Combining and using C\'ea's lemma in the energy norm (with the patchwise localization above in place of a global form comparison),
\begin{equation}\label{eq:supp_graded_energy}
\|u-u_h\|_{H^{\us}(\cG)}\le C_{\varepsilon'}\,h^{\min(\us+\vartheta,\,\alpha-\us)-\varepsilon'}\|f\|_{H^\vartheta(\cG)}.
\end{equation}

\emph{Step 2: duality.} Let $\psi\in L_2(\cG)$ and $z=A^{-1}\psi$. Then $z$ admits the same decomposition with $\vartheta=0$, so~\eqref{eq:supp_graded_energy} gives the dual energy rate $\min(\us,\alpha-\us)-\varepsilon'=\us-\varepsilon'$, using $\alpha\ge2\us$ (valid since $\us>d/4$). Galerkin orthogonality and the standard Aubin--Nitsche argument then yield
\[
\|u-u_h\|_{L_2(\cG)}\le C\,\|u-u_h\|_{H^{\us}}\inf_{\chi\in\Vh}\|z-\chi\|_{H^{\us}}/\|\psi\|_{L_2}
\le C_{\varepsilon}\,h^{\min(2\us+\vartheta,\,\alpha)-\varepsilon}\|f\|_{H^\vartheta(\cG)},
\]
which is~\textup{(\ref{eq:graded_resolvent})}. At $\vartheta=0$ the rate is $2\us-\varepsilon${, because} the regular pieces limit both factors, and no grading improves this, consistent with the data-regularity barrier.
\end{proof}

\begin{proof}[Proof of the graded fractional estimate~\textup{(\ref{eq:graded_frac})}]
The argument repeats the proofs of \Cref{lem:resolvent_variable}, \Cref{prop:spectral_basic}, and \Cref{prop:iterate} verbatim, with the quasi-uniform interpolation and duality rates replaced by their graded counterparts from~\textup{(\ref{eq:graded_resolvent})}; we indicate only the substitutions. In the shifted resolvent bounds entering the Balakrishnan integral, the primal ceiling $\us+\tfrac12$ and the dual rate $r_g$ are replaced by $\alpha$ and $2\us$, with the graded interpolation estimates of Step~1 above playing the role of \Cref{lem:local_energy_interp} in the two-parameter $(h,t)$ treatment of \Cref{lem:resolvent_variable}; this gives the bound $C_\varepsilon h^{\min(2\us+\vartheta,\,\alpha)-\varepsilon}(t+\lambda_1)^{-1+\varepsilon}$ pointwise in $t$, whose Balakrishnan integral is finite for $\tau\in(\varepsilon,1)$; the rate is $\tau$-independent there, and equals~\textup{(\ref{eq:graded_frac})} for $\tau\le1$ since then $\max(2\tau,2)\us+\vartheta=2\us+\vartheta$. For $\tau=2$, the telescoping $A^{-2}-A_h^{-2}\Pi_h=(A^{-1}-A_h^{-1}\Pi_h)A_h^{-1}\Pi_h+A^{-1}(A^{-1}-A_h^{-1}\Pi_h)$ is estimated as in \Cref{prop:iterate}{. The} first term applies~\textup{(\ref{eq:graded_resolvent})} with data $w=A_h^{-1}\Pi_hg\in H^{2\us-\varepsilon'}$ (the uniform bound on $\|w\|_{H^{2\us-\varepsilon'}}$ is proved exactly as in \Cref{prop:iterate}, using~\eqref{eq:supp_graded_energy} in place of the quasi-uniform energy estimate), and the second term is handled by duality with $\phi\in H^{2\us-\varepsilon'}$; both yield $C_\varepsilon h^{\alpha-\varepsilon}$ (only $\vartheta=0$ is needed at $\tau=2$, and $\alpha<4\us$). Interpolating between $\tau=1$ and $\tau=2$ through the Balakrishnan representation, as in \Cref{cor:general_tau}, gives $\rho^{\rm gr}_\tau(\us,\vartheta)=\min(\max(2\tau,2)\us+\vartheta,\,\alpha)$ for all $\tau\in(0,2]$.
\end{proof}

\makeatletter
\let\doi\relax
\makeatother

\section{Synthetic validation of the estimation scheme}\label{sec:synthetic}

\begin{figure}[tbp]
\centering
\includegraphics[width=0.4\textwidth]{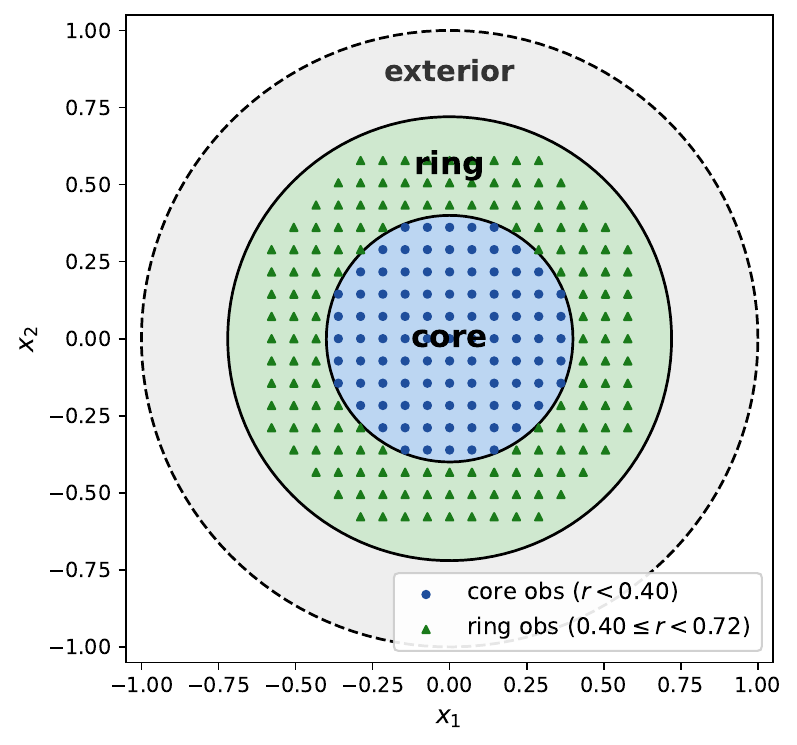}
\caption{Synthetic nested-disk domain on the unit disk ($R=1$){. The} core disk ($r<0.40$, blue) and the ring ($0.40\le r<0.72$, green) are the two regions with different unknown smoothness, inverse range and scale parameters, embedded in an exterior region ($0.72\le r<1$, grey) whose parameters are tied to those of the ring. Markers show the $n_o=249$ observation locations: $97$ in the core, $152$ in the ring. However, in the model implemented an observation belongs to the region of the mesh cell that contains it, which puts four points with $r$ just above $0.40$ into the core, so that the regions have $101$ and $148$ observations, respectively.}
\label{fig:nested_domain}
\end{figure}

Before applying the maximum-likelihood estimation procedure to the real ERA5 data of \Cref{sec:ip_numerics}, we validate it on synthetic data generated from the model itself, where the ground truth is known. We use a two-region nested-disk geometry on the unit domain $\cG$ (radius $R=1$){, with} a central \emph{core} disk ($r<0.40$) and a surrounding \emph{ring} ($0.40\le r<0.72$), embedded in an absorbing exterior region ($0.72\le r<1$) whose parameters are tied to those of the ring. Each interior region carries its own smoothness and inverse range, with true values $s_{\mathrm{core}}=0.80$ and $s_{\mathrm{ring}}=0.62$ (equivalently $\nu_{\mathrm{core}}=0.60$ and $\nu_{\mathrm{ring}}=0.24$), and $\kappa_{\mathrm{core}}=1.0$ and $\kappa_{\mathrm{ring}}=3.0$, and marginal scales $\mu_{\mathrm{core}}=1.0$ and $\mu_{\mathrm{ring}}=2.0$. The geometry and the observation locations are shown in \Cref{fig:nested_domain}; the finite element mesh has 1,536 cells and 801 DoF.

We draw $n_r=480$ independent replicates at $n_o=249$ observation locations ($97$ in the core, $152$ in the ring) and add independent Gaussian observation noise with known standard deviation $\sigma_o=0.1$. The replicates are exact samples of the discrete model, computed with a dense Cholesky factorization of $\underline A$ at the true parameters, and the far field is assembled with the region-dependent kernels of each pair of elements (\Cref{sec:discr}). We estimate $\theta_{\mathrm s}=(s_{\mathrm{core}},s_{\mathrm{ring}},\kappa_{\mathrm{core}},\kappa_{\mathrm{ring}})$ and $\theta_{\mathrm c}=(\mu_{\mathrm{core}},\mu_{\mathrm{ring}})$ by the nested scheme of \Cref{subsec:nest_max_like} (BOBYQA for both levels, likelihood by the posterior-precision route of \Cref{sec:scalable_max_like}). The experiment is repeated on $20$ independent data sets and \Cref{tab:synthetic} reports the mean and the standard deviation of the estimates. The inverse ranges ($\kappa$'s) are the least precisely determined because the diameter of the domain is below the correlation ranges. 

\begin{table}[tbp]
\centering
\caption{True parameters of the synthetic nested-disk experiment and their maximum-likelihood estimates on $20$ independent data sets ($n_o=249$ observation locations, $n_r=480$ replicates each).}
\label{tab:synthetic}
\begin{tabular}{lcccccc}
\toprule
 & $s_{\mathrm{core}}$ & $s_{\mathrm{ring}}$ & $\kappa_{\mathrm{core}}$ & $\kappa_{\mathrm{ring}}$ & $\mu_{\mathrm{core}}$ & $\mu_{\mathrm{ring}}$ \\
\midrule
True                & $0.80$  & $0.62$  & $1.00$ & $3.00$ & $1.00$  & $2.00$ \\
Mean of the estimates & $0.799$ & $0.619$ & $0.96$ & $2.99$ & $1.005$ & $2.007$ \\
Standard deviation  & $0.005$ & $0.005$ & $0.16$ & $0.27$ & $0.031$ & $0.075$ \\
\bottomrule
\end{tabular}
\end{table}

\section{Implementation details of the likelihood evaluation}
\label{sec:supp_implementation}

This section describes the implementation of \Cref{sec:discr} and \Cref{sec:scalable_max_like} that is used in the experiments with piecewise constant $s$ and $\kappa$ (\Cref{sec:sampling_numerics_disks,sec:sampling_numerics_MA,sec:ip_numerics} and \Cref{sec:synthetic}).

For the near field, the graded substitution of each Duffy rule uses the order of the singularity of the element pair, which is $s|_T$ for $T=T'$ and $\beta=(s|_T+s|_{T'})/2$ for touching pairs. The transformed integrand then has no residual algebraic factor, and the rule remains accurate for fractional orders close to one. As for the far field, when $s$ and $\kappa$ are piecewise constant on regions, the kernel of a pair of elements depends on the regions of both, and an admissible block whose clusters contain several regions is no longer smooth. In the small experiments (\Cref{sec:sampling_numerics_disks,sec:sampling_numerics_MA} and \Cref{sec:synthetic}) we assemble $\underline K$ and the density $\rho_{\cT_h}$ directly, element pair by element pair with tabulated kernels for every pair of regions, at $O(N^2)$ cost, and $\underline A$ is a dense matrix. In \Cref{sec:ip_numerics} the matrix $\underline A$ is never formed, and its TLR tiles are built one by one. For a pair of well-separated tiles, the kernel of each pair of regions is interpolated at $10\times10$ Chebyshev points per tile, which is the low-rank form of an admissible block of an $\mathcal{H}^2$ matrix, and the result is compressed to the tolerance $10^{-12}$. The other tiles are computed by the quadrature of the direct assembly and then compressed. The density $\rho_{\cT_h}$ is computed with an $\mathcal{H}^2$ matrix whose clusters lie in single regions. On the mesh of \Cref{sec:ip_numerics}, $\log\det\underline A$ computed from these tiles and from the directly assembled matrix agree to $10^{-7}$, for a value of $2.6\times10^4$.

The TLR Cholesky factorization is left-looking. The Schur-complement update of block column $j$ from all previously factored columns, $\sum_{k<j}L_{ik}L_{jk}^\top$ with $L_{ik}L_{jk}^\top=U_{ik}(V_{ik}^\top V_{jk})U_{jk}^\top$, is accumulated for all tiles $i\ge j$ by a single dense matrix product, each updated off-diagonal tile is compressed to the absolute tolerance $\epsilon$ by an adaptive randomized range finder, and its low-rank factor is completed by a triangular solve with the dense diagonal factor. This product costs about $qN^3/(6b)$ multiplications for mean tile rank $q$ and tile size $b$, more than the $O(N^2)$ of low-rank updates with $b\approx N^{1/2}$ and bounded ranks, but the work is done in large BLAS-3 calls. With $b=512$ a matrix of order $5.4\times10^4$ ($q\approx10$) is factorized in $5$ to $8$\,s on one $64$-core node, of which $2$\,s are spent in the Schur updates, against about $30$\,s for a dense Cholesky factorization. For the same mesh refined once, of order $2.2\times10^5$ ($q\approx4$), the factorization takes $67$\,s on the same type of node, of which $45$\,s are spent in the Schur updates. In \Cref{sec:ip_numerics} the products with $\underline A$ in \Cref{alg:qpost} use its TLR tiles, and the few high-rank tiles of $\underline Q$ next to the diagonal are computed exactly from them.

Finally, for piecewise constant $\mu$ we write $\mu_r=c_r/a$ with $c_{r_0}=1$ for a reference region $r_0$. For fixed scale ratios $c_r$ and relative nuggets, the maximizing $a$ satisfies $a^2=\sum_k y^{(k)\top}\widetilde C^{-1}y^{(k)}/(n_r n_o)$, where $\widetilde C$ is the covariance at $a=1$. The inner search of \Cref{subsec:nest_max_like} therefore runs only over the $c_r$ and the relative nuggets.

\section{Additional figures of the sampling experiments}
\label{sec:supp_figures}

\begin{figure}[tbp]
  \centering
  \includegraphics[width=0.8\textwidth]{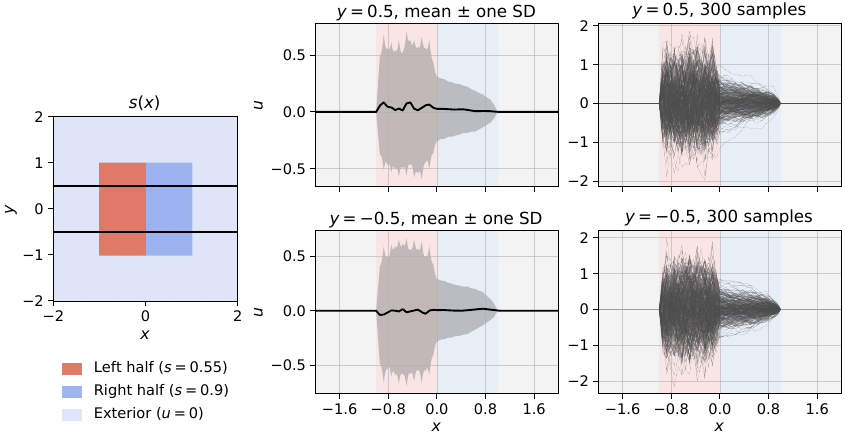}
  \caption{Square domain. $s(x)$ with the two cuts (left); profiles at $y=0.5$ (top) and $y=-0.5$ (bottom), mean $\pm$ one standard deviation (shaded) and the $300$ samples; red: left half ($s=0.55$), blue: right half ($s=0.9$), grey: exterior ($u=0$).}\label{fig:expB_profiles}
\end{figure}

\begin{figure}[tbp]
  \centering
  \includegraphics[width=0.8\textwidth]{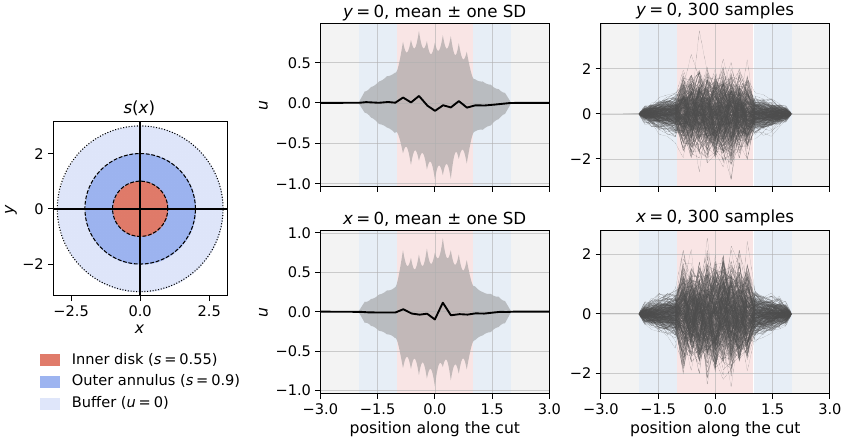}
  \caption{Concentric disks: $s(x)$ with the two cuts (left); profiles along $y=0$ (top) and $x=0$ (bottom), mean $\pm$ one standard deviation (shaded) and the $300$ samples; red: inner disk ($s=0.55$), blue: outer ring ($s=0.9$), grey: exterior ($u=0$).}\label{fig:expC_profiles}
\end{figure}

\Cref{fig:expB_profiles,fig:expC_profiles} show cuts through the $300$ samples of the first two sampling experiments (\Cref{sec:sampling_numerics_sq,sec:sampling_numerics_disks}), together with their mean $\pm$ one standard deviation. The change of the correlation structure across the interface is visible in the width of the envelope and in the length scale of the fluctuations. The profiles of the land--water experiment are shown in \Cref{fig:expA_profiles}.

\section{Details of the continental-scale ERA5 experiment}
\label{sec:supp_era5}

The projection used in \Cref{sec:ip_numerics} is a Lambert conformal conic projection centred at $82^\circ$W and $34^\circ$N, with standard parallels at $24^\circ$N and $44^\circ$N. The $44$ contrasts are fixed combinations of the $46$ July fields. They are orthonormal and orthogonal to a constant and to a linear trend in the year, so that they do not depend on the mean field or on the trend. The four features that define the regions are computed from the $528$ monthly means of $1979$--$2022$ and standardized before the clustering, and fragments of fewer than $60$ grid points are merged into a neighbouring region.

These choices come from a preliminary fit of the model~\textup{(\ref{eq:obsmodel})} with a common nugget, in which only the mean field was removed and all $38{,}901$ grid points of $\cD$ were used. Samples of that fit differed from the data in three ways. Over the open ocean, half the mean squared difference between the anomalies at neighbouring grid points was $0.001$ to $0.002\,^\circ$C$^2$, an order of magnitude below the common nugget of $0.010\,^\circ$C$^2$, which was determined mainly by the land. The warming trend, which is shared by all locations in a given year, appeared as long-range dependence. Finally, the variance of the latent field decays towards $\partial\cD$, outside of which the field vanishes, whereas the variance of the data does not. The standard deviation of the model was $0.4$ times that of the data within one unit of length of $\partial\cD$ and $0.7$ times between one and two units, and the two agreed only at a distance of four. We therefore let the nugget depend on the region, removed the trend and kept only the grid points at distance at least $4$ from $\partial\cD$. Rescaling the latent field by its model standard deviation at the observations, which makes the marginal variance uniform, does not solve the boundary problem. With correlation ranges comparable to the size of $\cD$ it makes the local variability non-uniform instead, and the maximum likelihood estimates then have short practical ranges and, over land, a variance five to nine times below that of the data.

All computations ran on one $64$-core node (AMD EPYC 7713, $64$ MPI ranks). An outer evaluation takes about $40$\,s, of which $25$\,s are spent on the near field (Gauss orders $3$ and $7$ in the Duffy rules) and the $\mathcal{H}^2$ density, $5$\,s on the tiles of $\underline A$, $7$\,s on its TLR Cholesky factorization and $5$\,s on \Cref{alg:qpost}. The resulting TLR form of $\underline Q$ has mean and maximal tile ranks $9$ and $186$ and occupies $0.6$\,GB. With a dense $\underline A$ and dense products in \Cref{alg:qpost} the same step takes about $175$\,s. An inner evaluation takes $6$\,s, of which about $5$\,s are spent in the TLR Cholesky factorization of $\underline Q_{\mathrm{post}}$ and $0.7$\,s in the refined solves for the $44$ replicates. Each inner search uses at most $150$ evaluations and stops earlier once $15$ consecutive evaluations improve the log-likelihood by less than $10$. The outer search started at the shape parameters of the preliminary fit, where the log-likelihood is $1{,}342{,}799$, with an initial trust-region radius of $0.06$ in variables scaled to the unit interval between their bounds. It met the stopping criterion of BOBYQA after $387$ outer evaluations and about $19{,}400$ inner evaluations. The estimates in \Cref{tab:era5_large} are its end point, evaluated again with Gauss orders $4$ and $9$ in the Duffy rules, the tolerance $10^{-12}$ and an inner search of $250$ evaluations, which changes the log-likelihood from $1{,}367{,}716.3$ to $1{,}367{,}737.5$. At this point the log-determinants of $\underline A$ computed from the TLR factor and from a dense Cholesky factorization agree to $2\times10^{-10}$, as do the two values for $\underline Q_{\mathrm{post}}$, and the log-likelihoods obtained with \Cref{alg:qpost} and with the exact $\underline Q$ agree to $10^{-5}$, for a value of $1.37\times10^{6}$. On a mesh with twice as many DoF, refitting only the scales and the nuggets at the estimated smoothness and inverse ranges changes the scales by less than $4\%$, but reduces the nugget standard deviations over cold, high-plains and mid-latitude land and the shelf to between a fifth and a third of their values in \Cref{tab:era5_large}, so that these nuggets partly absorb the discretization error.

\begin{figure}[tbp]
  \centering
  \includegraphics[width=0.99\textwidth]{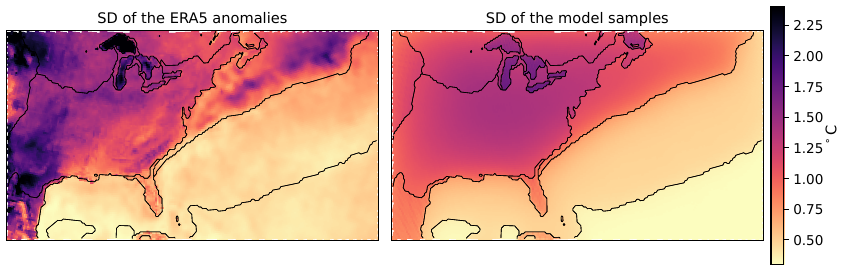}
  \caption{Pointwise standard deviation of the detrended July anomalies (left) and of the samples of the fitted model (right); black lines are the region boundaries.}
  \label{fig:supp_sd}
\end{figure}

Besides the maps in \Cref{fig:era5_samples}, which show samples of the fitted model, we compare the pointwise standard deviations of all the samples drawn from the fitted model with those of the data (\Cref{fig:supp_sd}). The ratio of the standard deviations within the regions is $0.80$, $0.67$, $0.88$ and $0.62$ for the four land regions, $0.74$ for the Great Lakes region, $0.82$ for the shelf water, and $0.99$ and $0.72$ for the two open-ocean regions. The samples are therefore less variable than the data in every region except the subtropical Atlantic, where the two agree.

\bibliographystyle{plainnat_initials}
\bibliography{ref}

\end{document}